\documentclass{aa}

\usepackage{graphicx}
\usepackage{txfonts}
\usepackage{xcolor}
\usepackage{booktabs}
\begin{document}
\makeatletter\@ifundefined{nolinenumbers}{}{\nolinenumbers\let\linenumbers\relax}\makeatother

%%%%%%%%%%%%%%%%%%%%%%%%%%%%%%%%%%%%%%%%
% if you use custom commands in your title,
% ensure to check your title when submitting!
%%%%%%%%%%%%%%%%%%%%%%%%%%%%%%%%%%%%%%%%
%   \title{\texttt{MACCHININOS}: MAchine-learning Cascade Classification via HIerarchical Nested INference On variable Stars}
      \title{Gaia Data Release 4: \texttt{MACCHININOS}: MAchine-learning Cascade Classification via HIerarchical Nested INference On variable Stars}
   \subtitle{}

%%%%%%%%%%%%%%%%%%%%%%%%%%%%%%%%%%%%%%%%
% Please separate each author with the \and command
%
% Use the \corrauth to provide the corresponding
% author address. It will be automatically inserted as 
% footnote in the PDF output.
%
% Please DO NOT include ORCIDs next to author names.
% Instead, please provide an active address for each coauthor:
% it will be automatically extracted by EDPS editorial system, 
% and co-authors will be be able to authenticate their ORCID.
%
% Only authenticated ORCIDs will be taken into account.
% ORCIDs included here will be removed.
%%%%%%%%%%%%%%%%%%%%%%%%%%%%%%%%%%%%%%%%

   \author{L. Monti\inst{1}\corrauth{lorenzo.monti@inaf.it}        % use \corrauth for the corresponding author
        \and A. Garofalo\inst{1}\email{alessia.garofalo@inaf.it}
        \and G. Clementini\inst{1}\email{gisella.clementini@inaf.it}
        \and T. Murvaveva\inst{1}\email{tatiana.muraveva@inaf.it}
        \and R. Molinaro \inst{2} \email{roberto.molinaro@inaf.it}
    }

   \institute{INAF – Osservatorio di Astrofisica e Scienza dello Spazio di Bologna, via Piero Gobetti 93/3, 40129 Bologna, Italy 
   \and 
   INAF – Osservatorio Astronomico di Capodimonte, Salita Moiariello 16, 80131 Napoli, Italy
   }

   \date{Received September 30, 20XX}

% \abstract{}{}{}{}{}
% 5 {} token are mandatory
 
  \abstract
  % context
  {
  Machine learning (ML) techniques are being actively explored to handle the large volumes of variable sources observed by the \textit{Gaia} mission. The forthcoming \textit{Gaia} Data Release 4 (DR4) encompasses 66~months of observations, allowing the Specific Object Study (SOS) Cep\&RRL pipeline, the module specifically devoted to validate and characterise RR Lyrae (and Cepheid) candidates observed by {\it Gaia}, to confirm the classification and derive highly precise pulsation parameters for hundreds of thousands of RR~Lyrae (RRL) stars.}
  % aims
  {We aim to optimize the validation process of Gaia DR4 RR Lyrae candidates by developing an automated classification framework to support traditional pipeline procedures.}
  % methods
  {We developed \texttt{MACCHININOS}, a hierarchical \textit{Funnel Architecture} chaining an unsupervised Autoencoder gate, a permissive Balanced Random Forest \textit{Gatekeeper}, an in-context-learning \textit{Specialist} (TabPFN) and an XGBoost \textit{Generalist}, with an explicit rejection-fallback path for ambiguous candidates. To test and validate its performance on a selected sub-sample of Gaia DR4 sources, two model variants were implemented operating on 17 and 13 tabular descriptors, the latter dispensing with third-order Fourier parameters undetermined for poorly sampled sources. Both were trained on $\sim$188\,000 verified RRLs and 11\,939 catalogued contaminants.}
  % results
  {The cascade reaches a precision and a recall of $0.94$ on the rare sub-types in both variants, halving the rare-class losses of four flat classifiers trained on the same data, each evaluated at its own optimal threshold. The anomaly gate rejects $\sim 91\%$ of the contaminants while retaining $\sim 95\%$ of the genuine RRLs, and the overall contaminant rejection exceeds $99.8\%$. Of the resulting candidates, 29\,828 survive the Period--Wesenheit validation: 21\,987 have a literature counterpart and 7\,841 are potential new discoveries, while 16\,215 were present in the DR3 general classifier tables but absent from the DR3 \texttt{vari\_rrlyrae} catalogue.}
  % conclusions
  {\texttt{MACCHININOS} provides a homogeneous and reproducible validation layer complementing the SOS Cep\&RRL analysis, concentrating the residual human effort on the genuinely ambiguous objects. The framework is directly transferable to future releases and to wide-field surveys such as the LSST.}

   \keywords{Methods: data analysis --
                Methods: statistical --
                Techniques: photometric --
                Stars: variables: RR Lyrae
               }
               
\titlerunning{Gaia Data Release 4: \texttt{MACCHININOS} A\&A XXX, AXX (2026)}
\authorrunning{%Gaia Collaboration: 
L. Monti}

   \maketitle

%%%%%%%%%%%%%%%%%%%%%%%%%%%%%%%%%%%%%%%%%%%%%%%%%%%%%%%%%%%%%%
\section{Introduction}
 ESA's \textit{Gaia} mission has revolutionized our understanding of the Milky Way and its stellar populations. Among its most important products are the catalogs of stellar variability \citep{eyer2023gaia, DR4-DPACP-255}, which have driven major improvements in the field. Since its early data releases, \textit{Gaia} has delivered detailed characterizations of large samples of periodic variables, with RR Lyrae (RRL) stars playing a key role. As primary distance indicators and tracers of old populations, the refinement of these RRL catalogs across successive releases is crucial for galactic archaeology and stellar pulsation theories.
A fundamental part of this process, %leading up to 
in preparation for the upcoming \textit{Gaia} Data Release 4 (DR4), is the validation of RRL candidates identified by the classifiers of the general variability pipeline processing \textit{Gaia}'s time-series data
\citep[see][for details]{DR4-DPACP-258}. This validation relies on a dedicated pipeline for the analysis and  %identification, 
classification of the RRL and Cepheid candidates, and the full characterization of the confirmed ones: % known as 
the Specific Object Studies (SOS) Cepheid \& RR Lyrae (SOS Cep\&RRL) pipeline \citep[see][]{Clementini-2016, Clementini-2019, Clementini-2023}. %, operating within the Coordination Unit 7 (CU7) framework. 
The pipeline analyzes photometric time-series from the three \textit{Gaia} bands ($G$, $G_{\rm BP}$, and $G_{\rm RP}$), as well as radial velocity time-series. For DR4, the pipeline %will 
also incorporated $G_{\rm RVS}$ time-series photometry \citep{2023A&A...674A...6S}, further %significantly 
expanding the dataset available for source characterization. Over time, the SOS pipeline has been updated to handle the increasing volume of data and epochs. This accumulation of data enables a more accurate analysis of the light curves, providing increasingly reliable pulsational and astrophysical parameters. For all confirmed sources, published in the dedicated \texttt{vari\_rrlyrae} table, these parameters provide the community with a comprehensive dataset combining robust pulsation properties and physical insights \citep[see][]{Clementini-2016, Clementini-2019, Clementini-2023}. In preparation for \textit{Gaia} DR4, %future data releases, 
modern machine learning (ML) techniques capable to handle the overwhelming amount of data expected  from ongoing and future data releases are being explored to automate and improve the classification of \textit{Gaia} variable stars \citep[e.g.,][]{Huijse-2025}. 
%The upcoming 
DR4 covers the initial 66 months of \textit{Gaia}'s observations, nearly doubling the 34-month baseline of 
\textit{Gaia} Data Release 3 (DR3). This extended coverage and more uniform time-sampling allow the SOS pipeline to derive highly accurate pulsation parameters for RRLs. The enhanced precision of these features provides a reliable dataset to train and test automated classification models. 
For this reason, we integrated a hierarchical ML approach into the validation process of the DR4 RRL candidates to support traditional procedures, exploiting these specific parameters on a selected sub-sample of sources.

Our approach operates entirely downstream of the SOS Cep\&RRL analysis: it does not re-derive any pulsation parameter, but takes as input the parameters that the pipeline delivers for the sources it has processed, and exploits them to support the subsequent validation step. The need to automate that step is dictated by both the size and the internal structure of the sample. The DR4 candidate list comprises millions of sources, a volume for which the visual inspection of individual light curves and diagnostic diagrams, the traditional backbone of the RRL validation \citep[see][]{Clementini-2019,Clementini-2023}, becomes increasingly demanding within the release schedule. More importantly, the effort required is not uniformly distributed across the sample. The vast majority of the candidates are well-sampled fundamental-mode (RRab) and first-overtone (RRc) pulsators, which occupy well-defined regions in the period--amplitude and period--Fourier-parameter planes and are comparatively straightforward to confirm. Attention is therefore directed towards a much smaller, yet astrophysically %more 
valuable, population consisting of the double-mode pulsators (RRd and anomalous RRd —aRRd), which comprise only a fraction of a per cent of the sample, together with sources characterized by incomplete or atypical parameter vectors, largely resulting from sparse or noisy sampling. A ML classifier operating on the SOS pulsation parameters applies the same diagnostics used by the expert eye, but does so homogeneously and reproducibly, and returns for each source a posterior probability that makes the confidence of the assignment explicit.
The hierarchical nature of the approach follows from this structure of the problem. Where the class prior spans more than two orders of magnitude, a single flat model has to trade completeness against purity through one global decision boundary \citep[e.g.,][]{he2009learning,hosenie2020imbalance}, as the reference classifiers of Sect.~\ref{sec:baseline} confirm. A well-established strategy for mitigating class imbalance consists in decomposing the taxonomy into a sequence of simpler, locally balanced classification tasks \citep{silla2011survey}. This approach has already proven effective for the classification of variable sources in large-scale surveys \citep[e.g.,][]{sanchez2021alert}. Following the same rationale, we designed \texttt{MACCHININOS}\footnote{\url{https://github.com/LorenzoMonti/macchininos}} as a \textit{Funnel Architecture} (Sect.~\ref{sec:methodology}), where completeness and purity are pursued by dedicated modules that can be optimised independently. Rather than imputing the high-order Fourier parameters left undetermined for poorly sampled sources, the same modularity lets the funnel be instantiated in two variants, on the full and on a reduced set of descriptors.
As a support to the DR4 validation of RRLs, this design offers three practical advantages. First, the reliability of the sub-type assignment: the cascade reaches a precision and a recall of $0.94$ on the rare sub-types, so that RRd and aRRd candidates can be singled out from the bulk of the sample without inflating their number with spurious identifications. Second, completeness without imputation: the reduced-feature branch also covers faint or sparsely sampled sources, in particular low-amplitude RRc stars, for which the third-order Fourier parameters are not available. Third, traceability and scalability: every source exits the pipeline with a stage tag that records the path it followed, so that the genuinely ambiguous objects are explicitly marked and the visual inspection can be directed towards them first, and the full candidate list is processed in a few minutes of wall-clock time on a small GPU allocation, so that the procedure can be repeated at each iteration of the pipeline. \texttt{MACCHININOS} is therefore conceived as a complement to the SOS Cep\&RRL analysis, providing a homogeneous and fully reproducible layer that concentrates the residual human effort where it is scientifically most valuable.

This method paper describes the pipeline and evaluates its performance on the DR4 RRL candidates; it is organized as follows. In Section~\ref{sec:data}, we present the data selection, the feature engineering process, and the creation of the reference dataset, including the injection of contaminants and synthetic noise. Section~\ref{sec:methodology} describes the methodology and the details of the Funnel Architecture. The performance evaluation and metrics are discussed in Section~\ref{sec:validation}, followed by the astrophysical validation and discussion in Section~\ref{sec:astro_validation}. Finally, Section~\ref{sec:conclusions} summarizes our main conclusions, while the computational deployment and scalability of the pipeline are described in Appendix~\ref{sec:c_depl}. 

%%%%%%%%%%%%%%%%%%%%%%%%%%%%%%%%%%%%%%%%%%%%%%%%%%%%%%%%%%%%%%
\section{Data and Feature Engineering}\label{sec:data}
\begin{figure*}[h!]
    \centering
    \includegraphics[width=0.5\textwidth]{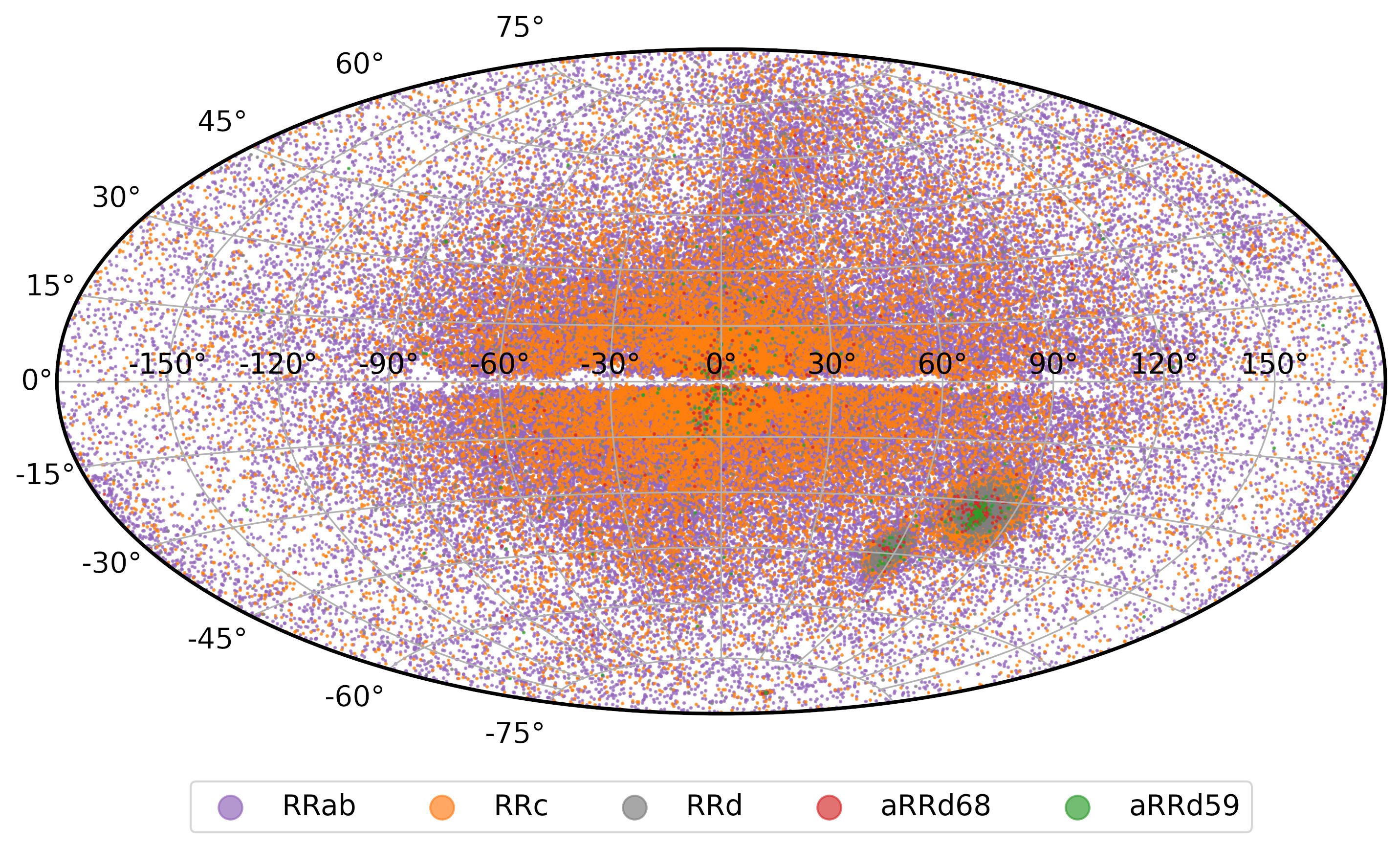}
    \includegraphics[width=0.6\textwidth]{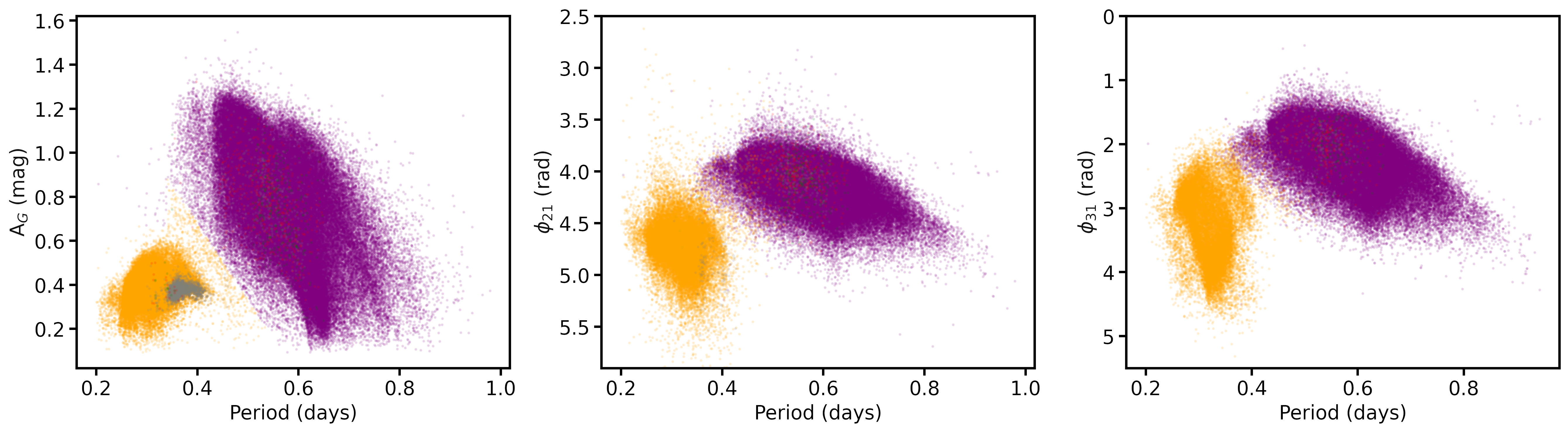}
    \caption{\textit{Top panel:} Spatial distribution of the training set in Galactic coordinates. \textit{Bottom panels:} Distribution of the sample in the diagnostic planes: $A_{G}$, $\phi_{21}$ and $\phi_{31}$ as a function of the Period (from left to right). Colors represent the different RR Lyrae classes identified by the SOS Cep\&RRL pipeline: RRab (purple), RRc (orange), RRd (gray), aRRd68 (red) and aRRd59 (green).}
\label{fig:tset}
\end{figure*}
%%%%%%%%%%%%%%%%%%%%%%%%%%%%%%%%%%%%%%%%%%%%%%%%%%%%%%%%%%%%%%%%%%
\subsection{Reference dataset}\label{subsec:reference_dataset}

\par\noindent
The reference dataset used to train our hierarchical ML pipeline was constructed starting from the combination of two samples of RRL stars from the {\it Gaia} DR3 catalogs, which were cross-identified in the DR4 data via coordinates matching. The first sample consisted  of RRL stars confirmed by the SOS Cep\&RRL pipeline and published in the DR3 \texttt{vari\_rrlyrae} table  \citep{Clementini-2023}. This was supplemented by a  sample of RR Lyrae candidates identified by the general classifier of the {\it Gaia} DR3 variability pipeline, which relies on supervised ML techniques \citep{Rimoldini-2023}, and included  approximately 30\,000 more sources than the \texttt{vari\_rrlyrae} catalog. These additional sources $-$derived initially by cross-matching with RRL catalogs in the literature$-$ were not included in  the DR3 \texttt{vari\_rrlyrae} table due to discrepancies in the period or classification inferred from the DR3 data and the values reported in the literature (see sect.~2 in \citealt{Clementini-2023} for details). However, the extended coverage and more uniform time-sampling of the DR4 photometry along with software updates and refinements of the SOS pipeline (see \citealt{DR4-DPACP-274} for details) have allowed us to successfully resolve misclassifications and period issues. The updated pulsation parameters obtained for DR4 achieved robust agreement with the literature values for these sources, justifying their inclusion in the initial sample used to construct the training set.
 
Furthermore, as the updated DR4 SOS pipeline was designed to search for and identify new RRL subtypes \citep{DR4-DPACP-274}—specifically Blazhko RRLs \citep{Blazko-1907} and two classes of aRRd %anomalous double-mode 
stars (aRRd59 and aRRd68; \citealt{Molnar2022})—we ensured that our initial dataset includes representative samples of both Blazhko and aRRd targets. In particular, the Blazhko effect, which manifests as a long-period modulation of both the amplitude and phase of the stellar pulsation, can introduce significant scatter and shape variations in the folded light curves. The inclusion of these sources is therefore strategic for the training process; it is crucial that the classifier learns to recognize these modulated light curves as genuine RRL stars rather than misinterpreting the modulation as noise and erroneously discarding them. 

To increase the reliability of the training set, we applied a cleaning strategy to the initial sample, mirroring the procedures adopted by \citet{Clementini-2023} for the \textit{Gaia} DR3 RR Lyrae catalog. Through a multi-step filtering process based on period consistency, amplitude boundaries, and Fourier parameters, the final dataset was refined to approximately 188\,000 verified RR Lyrae stars.
First, for sources with available literature cross-matches, we required strict agreement between the literature period ($P_{\rm Lit}$) and the period derived by the SOS pipeline ($P_{\rm SOS}$), applying a threshold of $|P_{\rm Lit} - P_{\rm SOS}| \le 0.001$~days.  

For sources without literature counterparts, the validation relied entirely on $P_{\rm SOS}$ and its combination with the $G$-band amplitude ($A_G$), ensuring that both parameters fell within the well-established observational ranges (i.e., the Bailey diagram) for bona-fide RR Lyrae stars. Second, we performed a global quality check on all candidates to remove remaining non-physical outliers.
Finally, the validity of the sample was verified using the Fourier decomposition parameters of the light curves. Specifically, we inspected the $\phi_{21}$ and $\phi_{31}$ Fourier  %coefficients 
parameters as a function of period. The distribution of the final, cleaned sample in these diagnostic planes is shown in the bottom panels of Fig.~\ref{fig:tset}. 
%These diagrams allowed us to isolate and retain only the sources with well-defined pulsational parameters.
These diagrams allowed us to isolate and retain only those sources with pulsation parameters fully consistent with those of bona fide RR Lyrae stars.
Since our ML pipeline relies on having as many available parameters as possible to optimize its performance, we used these planes to filter out RRL candidates with incomplete or poorly determined Fourier coefficients that deviate from the distinct loci occupied by well-sampled, genuine RRL stars. This optimized training set also formed the basis of the final sample
%provided to Coordination Unit 7 (CU7)
used to train the official \textit{Gaia} DR4 classifiers of the RR Lyrae class in the general variability pipeline. %classification class.
The top panel of Fig.~\ref{fig:tset} shows the spatial distribution of the final training set. The sample spans a wide magnitude range from $G \sim 7.65$ to $21.83$~mag and exhibits broad coverage in terms of both amplitudes and pulsation properties. In terms of spatial distribution, the sources cover both the Galactic bulge and the halo, ensuring a representative training set for the classification model. 
The parameters included in this dataset were derived from the SOS Cep\&RRL pipeline updated for DR4. Most of these features were already available in the \textit{Gaia} DR3 \texttt{vari\_rrlyrae} table and along with new features specifically added for DR4 form the core of our ML pipeline. 
The features specifically selected to train the model are described in detail in the following section.
%The exact subset of features selected to train the model, along with the physical criteria behind their selection, are  discussed in detail in the following section.

\subsection{Feature Extraction}\label{subsec:fe}
To %effectively 
train our ML models and separate bona fide RR Lyrae stars from contaminating variable sources, we selected a set of 17 features derived directly 
from processing the {\it Gaia}'s time-series data with the SOS Cep\&RRL pipeline. 
%the time-series characterization of the {\it Gaia} SOS Cep\&RRL pipeline. 
While these parameters reflect %the 
intrinsic physical properties of the pulsators, they also serve as the primary numerical descriptors for the classification algorithms, accounting for both light-curve morphology and data quality.
The complete set of features provided to the classifier includes:
\begin{itemize}
    \item The pulsation period (\textit{Period}), which reflects the stellar structure via the pulsation relation and spans the range $0.2 < \textit{Period} < 1$~day for the RRL classes\footnote{Throughout this paper, \textit{Period} refers to the dominant, first-detected periodicity provided by the SOS Cep\&RRL pipeline, which is released in the public {\it Gaia} Archive as \texttt{pf} for fundamental-mode and
    \texttt{p1\_o} for first-overtone pulsators, depending on the final mode classification.}, and the phase extent of the $G$-band light curve rising branch (\texttt{phi\_rise}),  which quantifies the fraction of the pulsation cycle spent from minimum to maximum light \citep[for a detailed description see][and references therein]{DR4-DPACP-274}.
    \item The intensity-averaged $G$-band magnitude (\texttt{int\_average\_g}, $\langle G \rangle$) along with its uncertainty (\texttt{int\_average\_g\_error}), complemented by the $G$-band peak-to-peak amplitude (\texttt{peak\_to\_peak\_g}, $A_G$) and its error (\texttt{peak\_to\_peak\_g\_error}).
   \item The low-order Fourier decomposition parameters of the $G$-band time-series used to parametrize the non-linear morphology of the light curves \citep{SimonLee1981, Clementini-2016, Clementini-2019}, specifically the amplitude ratios ($R_{21}$, $R_{31}$; \texttt{r21\_g}, \texttt{r31\_g}) and the phase differences ($\phi_{21}$, $\phi_{31}$; \texttt{phi21\_g}, \texttt{phi31\_g}), each provided alongside its respective uncertainty (\texttt{r21\_g\_error}, \texttt{r31\_g\_error}, \texttt{phi21\_g\_error}, \texttt{phi31\_g\_error}).
    \item The total number of clean photometric transits in the $G$ band (\texttt{num\_clean\_epochs\_g}) and the specific light-curve quality flag (\texttt{lc\_quality\_flag\_g}), which helps the model identify noisy curves or poor fits \citep[see][]{DR4-DPACP-274}. Finally, we include the number of harmonics used in the Fourier fit of the primary period \texttt{nhg1}. %, is supplied to provide context on the fitting depth.
\end{itemize}
Crucially, the core parameters within this dataset (\textit{Period}, $A_G$, $\phi_{21}$, and $\phi_{31}$) perfectly mirror the  parameter space inspected for the
%physical quantities used for the visual inspection and 
empirical validation of the training set discussed in Sect.~\ref{subsec:reference_dataset}. By feeding the model with the exact same parameters that define our diagnostic planes, while complementing them with their formal errors and quality flags, we guarantee mathematical continuity between our astrophysical criteria and the algorithmic decision-making process, significantly reducing the impact of poorly sampled or noisy outliers.
 Furthermore, utilizing the light curve properties in the $G$ band (such as amplitude ratios and Fourier parameters) enhances the model's capability to reject eclipsing binaries and other variables that mimic RRL periods, while reinforcing the identification of different types of RRL stars. Multi-band information (e.g. color indexes) is subsequently utilized during the sample filtering/validation step via Period--Wesenheit relations (see Sect.~\ref{sec:astro_validation}) to reject non-RRL color contaminants (for details see \citealt{DR4-DPACP-274}).

\subsection{Injection of contaminants / Synthetic noise}\label{subsec:contaminants}
 
To ensure high reliability and minimize false positives, we strategically supplemented the training set with specific classes of contaminating sources that frequently mimic RR Lyrae signals. 
First, we included a %substantial 
sample of 3797 short-period variables with periods under one day, extracted from the Zwicky Transient Facility (ZTF) catalog \citep{Chen-2020}. This subset mainly consists of eclipsing binaries (EBs) and generic periodic variables whose periods and light-curve shapes overlap significantly with the RR Lyrae domain, often mimicking genuine RRL light curves and representing the dominant source of contamination. 
Second, we integrated 1\,446 Cepheids and 6\,696 EBs identified by the respective \textit{Gaia} SOS pipelines (\citealt{DR4-DPACP-275} and  \citealt{DR4-DPACP-264}, respectively).

These two classes represent the most critical sources of contamination for RRL stars. While long-period Classical Cepheids are easily distinguished by their longer timescales, short-period sub-types such as first-overtone Anomalous and Classical Cepheids vary in a period regime ($Period < 1$~day) that directly overlaps with RRLs. Without absolute luminosity constraints, their light-curve morphologies alone can easily degrade classification purity. Similarly, short-period contact EBs undergo smooth, sinusoidal light  variations that a classifier can easily misinterpret as first-overtone RRL pulsations due to the similar periods and apparent shape of the light-curves.

The intrinsic difficulty of resolving these complex boundaries in a single step highlights the need for a more specialized classification strategy. To address these specific overlaps without sacrificing completeness, we developed a hierarchical approach, which is detailed in the following section.
%%%%%%%%%%%%%%%%%%%%%%%%%%%%%%%%%%%%%%%%%%%%%%%%%%%%%%%%%%%%%%
\section{Methodology: The Funnel Architecture}
\label{sec:methodology}

The classification of pulsating variable stars from large-scale surveys is conventionally approached via monolithic, ``flat'' multi-class models. However, when operating on feature-engineered tabular data, where raw time-series are compressed into global photometric statistics and Fourier coefficients, flat classifiers systematically fail under extreme class imbalance. The decision boundaries of majority classes (e.g., fundamental-mode RRab and first-overtone RRc pulsators) over-smooth the high-dimensional feature space, inevitably swamping the subtle parametric signatures of rare subclasses (e.g., RRd and aRRd subtypes, that are integrated into the RRd class hereafter).

\begin{figure}[tbh]
    \centering
    \includegraphics[width=0.45\textwidth]{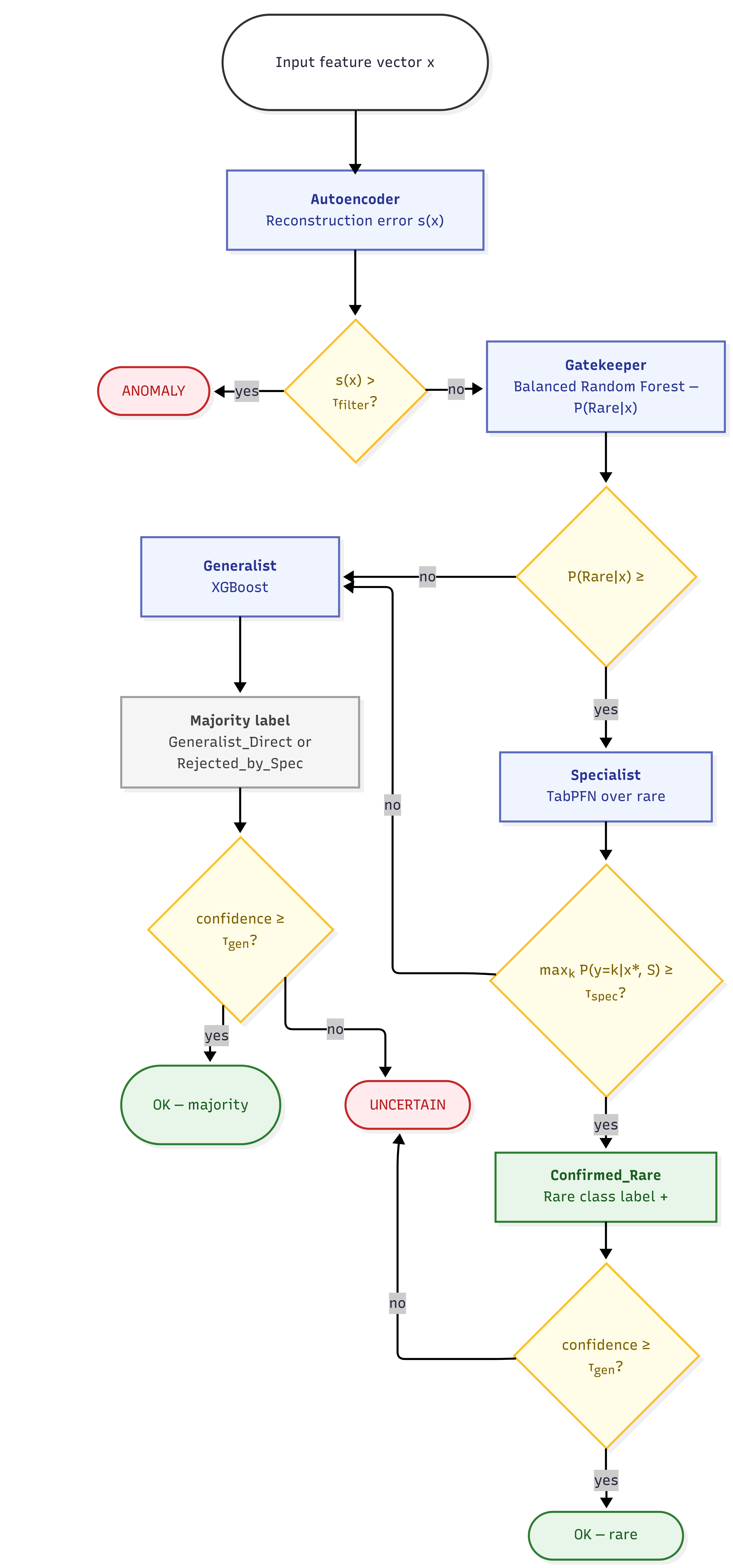}
    \caption{The \texttt{MACCHININOS} funnel. Each feature vector $\mathbf{x}$ is screened by the Autoencoder anomaly gate, then routed by the Gatekeeper either to the Specialist (rare candidates) or to the Generalist, with a fallback path returning low-confidence Specialist decisions to the Generalist. The choice of the Autoencoder as the anomaly filter is a model-selection step performed once per feature set, not per source; the comparison against the Isolation Forest is reported in Appendix~\ref{sec:ae}.}\label{fig:macchininos_flowchart}
\end{figure}

To dismantle this bottleneck, we introduce \texttt{MACCHININOS} (\textit{MAchine-learning Cascade Classification via HIerarchical Nested INference On variable Stars}), a sequential, routing-based framework. Rather than forcing a single model to learn the entire astronomical taxonomy, \texttt{MACCHININOS} acts as a ``Funnel Architecture'', filtering and routing each feature vector $\mathbf{x} \in \mathbb{R}^d$ through specialized modules based on data quality, anomaly scores, and probabilistic confidence. Figure \ref{fig:macchininos_flowchart} illustrates the complete data flow.

\subsection{The Dual-Pipeline Strategy for Heterogeneous Tabular Data}
\label{subsec:dual_pipeline}

The \textit{Gaia} scanning law dictates that the number of photometric transits varies wildly depending on the source's ecliptic latitude. Consequently, extracting a uniform set of features for all stars is mathematically impossible: sources with sparse sampling yield ill-posed Fourier decompositions, producing unreliable phase ($\phi_{ij}$) and amplitude ($R_{ij}$) ratios.

Instead of adopting harsh imputation strategies that could inject synthetic biases, \texttt{MACCHININOS} structurally bifurcates the data stream into two parallel pipelines:
\begin{enumerate}
    \item \textbf{The Primary Pipeline ($\mathcal{P}_{\mathrm{Full}}$):} Ingests the complete feature space $\mathbf{x}_{\mathrm{full}} \in \mathbb{R}^{d_1}$ (e.g., $d_1 = 17$), strictly applied to sources with sufficient epochs to yield robust high-order Fourier parameters (e.g., $\phi_{21}, \phi_{31}, R_{21}, R_{31}$).
    \item \textbf{The Secondary Pipeline ($\mathcal{P}_{\mathrm{Base}}$):} Acts as a secure fallback. It operates on a reduced feature space $\mathbf{x}_{\mathrm{base}} \in \mathbb{R}^{d_2}$ ($d_2 < d_1$, e.g., $d_2 = 13$), utilizing a reduced set of robust descriptors (e.g., peak-to-peak amplitudes and low-order Fourier parameters), which remain retrievable for uniformly sampled curves.%\textcolor{red}{\bf (GC: OK)}
\end{enumerate}
Both pipelines are structurally identical and enforce the funnel sequence described in the following subsections. At inference time each source is routed to exactly one of the two branches: the Light branch is applied only to the sources for which the high-order Fourier parameters are unavailable, so that the two output catalogues are disjoint by construction and their union contains no duplicated source.

\subsection{Unsupervised Manifold Filtering: Anomaly Gate}
\label{subsec:anomaly_filter}

Astronomical tabular datasets are inherently polluted by instrumental artifacts, photometric blending, and catastrophic feature-extraction failures. Feeding these corrupted vectors to a supervised classifier forces the model into unsupported regions of the feature space, leading to spurious high-confidence predictions.

\texttt{MACCHININOS} employs two candidate manifold filters, evaluated on a held-out validation set to select the most effective one for the given data regime:

\begin{enumerate}
    \item \textbf{Deep Autoencoder (AE):} To extract low-dimensional features from our dataset, we implemented a Deep Autoencoder architecture, following the dimensionality reduction framework established by \citet{hinton2006reducing}. Let $f_{\theta}$ and $g_{\phi}$ be the encoder and decoder networks, respectively. The AE is trained exclusively on a pristine dataset of verified variables to minimise the reconstruction error $\mathcal{L}_{\mathrm{MSE}} = \|\mathbf{x} - g_{\phi}(f_{\theta}(\mathbf{x}))\|_2^2$. During inference, the reconstruction error serves as the anomaly score $s(\mathbf{x}^*)$.

    \item \textbf{Isolation Forest (IF):} An ensemble of isolation trees \citep{liu2008isolation} that assigns each source an anomaly score $s(\mathbf{x}^*)$ based on the average path length required to isolate it from the dataset. Sources that are easy to isolate (short path length) are flagged as anomalous.
\end{enumerate}

Filter selection follows a two-criterion rule. Let $\mathrm{Purity}(f)$ be the fraction of verified variables correctly retained by filter $f$, and $\mathrm{CR}(f)$ be its contaminant recall, the 
fraction of known contaminants correctly flagged as anomalous on a held-out contamination set. The selected filter is:

\begin{equation}
    \hat{f} = \arg\max_{f \in \{\mathrm{AE,\, IF}\}} 
    \mathrm{CR}(f) \quad \text{s.t.} \quad 
    \mathrm{Purity}(f) \geq 0.95
    \label{eq:filter_selection}
\end{equation}

This constraint ensures that the chosen filter does not suppress genuine variable stars while maximising the rejection of contaminants. The rejection threshold $\tau_{\mathrm{filter}}$ is set to the $95^{\mathrm{th}}$ percentile of the validation score distribution for the AE, and to the default decision boundary for the IF. 
Sources yielding $s(\mathbf{x}^*) > \tau_{\mathrm{filter}}$ are flagged as \texttt{ANOMALY} and discarded. For both feature sets, the Autoencoder satisfied Eq.~(\ref{eq:filter_selection}) and was retained as the operating filter; the comparison against the Isolation Forest is reported in Appendix~\ref{sec:ae}.

\subsection{The Funnel Cascade: Hierarchical Routing}
\label{subsec:cascade}

Surviving feature vectors enter the core cascade, which routes data through three models: the \textit{Gatekeeper}, the \textit{Specialist}, and the \textit{Generalist}.

\subsubsection{The Gatekeeper}
The \textit{Gatekeeper} is implemented as a Balanced Random Forest \citep{chen2004using}, which applies per-tree random resampling across classes to counteract the severe class imbalance between common and rare pulsators. It's a binary classifier task trained solely to partition the feature space into two macro-categories: the overwhelming majority (e.g., RRab, RRc) and the minority (e.g., RRd, aRRd). It estimates the posterior probability $P(\mathrm{Rare} \mid \mathbf{x})$.

The routing logic is intentionally asymmetric to maximize the recall of minority classes. We establish a highly permissive routing threshold, $\tau_{\mathrm{gate}} = 0.05$. If $P(\mathrm{Rare} \mid \mathbf{x}) \ge \tau_{\mathrm{gate}}$, the source is deemed a ``rare candidate'' and funneled to the Specialist. If the probability falls below the threshold, the source is confidently routed to the Generalist. This low threshold over-samples the rare branch during inference, allowing a controlled influx of false positives that the Specialist is designed to resolve.

\subsubsection{The Specialist and Prior-Data Fitted Networks}
The Specialist operates in a statistical regime opposite to that of the Gatekeeper. It must recognise the parametric signature of the rare sub-types from a support set of only a few hundred examples: after the feature-completeness cut, the merged rare class contributes 483 sources to the Full training split and 958 to the Light one, against more than $1.2\times10^{5}$ majority-class objects. With a support set of this size, and in a feature space of 13--17 dimensions, conventional supervised learners are prone to overfitting and to returning poorly calibrated posterior probabilities, the severity depending on model capacity and on the dimensionality of the feature space; calibrated posteriors are precisely what the confidence-based routing of the funnel depends on. To overcome this, the Specialist is powered by a Prior-Data Fitted Network \citep[TabPFN;][]{hollmann2025tabpfn}, a transformer-based meta-learning model pre-trained via synthetic prior-data on a vast distribution of small classification tasks. Rather than fitting parameters iteratively on the target dataset, TabPFN performs \textit{in-context learning}: given a labelled support set $\mathcal{S} = \{(\mathbf{x}_i, y_i)\}_{i=1}^{N}$ of rare examples and an unseen query $\mathbf{x}^*$, it approximates the posterior predictive distribution $P(y \mid \mathbf{x}^*, \mathcal{S})$ in a single forward pass. This property makes TabPFN exceptionally well-suited for the rare-class regime: it does not require large training sets to converge, is naturally resistant to overfitting on small samples, and provides well-calibrated posterior probabilities essential for the subsequent routing logic.

The Specialist applies a confidence threshold $\tau_{\mathrm{spec}}$ to its output distribution. If $\max_k P(y=k \mid \mathbf{x}^*, \mathcal{S}) \geq \tau_{\mathrm{spec}}$, the source is classified as \texttt{Confirmed\_Rare} and exits the funnel with its rare-class label. Conversely, if the Specialist 
cannot commit to any rare class with sufficient confidence, the source is flagged as \texttt{Rejected\_by\_Spec} and redirected to the Generalist — a deliberate fallback mechanism that prevents the Specialist from forcing ambiguous objects into ill-fitting rare categories.

To prevent the Specialist from operating in a degenerate binary vacuum, its training set is augmented with a controlled sample of majority-class objects, labelled as a synthetic \textit{false alarm} class. This forces the Specialist to explicitly learn the boundary between genuine rare objects and majority-class sources that the Gatekeeper may have misrouted, rather than defaulting to a rare classification for any ambiguous input.

\subsubsection{The Generalist}
\label{subsubsec:generalist}

The \textit{Generalist} is the terminal node of the \texttt{MACCHININOS} funnel, designed to handle the two complementary data streams that reach it: sources 
confidently routed by the Gatekeeper as majority-class objects, and ambiguous rare candidates rejected by the Specialist via the\texttt{Rejected\_by\_Spec} 
mechanism.

The Generalist is powered by an Extreme Gradient Boosting classifier \citep{chen2015xgboost}, trained on the full majority-class subspace. XGBoost is particularly well-suited for this role: its gradient boosting framework excels at learning sharp, high-confidence decision boundaries on large, 
well-populated class distributions, and its native handling of feature importance provides an additional layer of interpretability. Unlike the Specialist, which operates in a low-data regime, the Generalist 
benefits from the statistical abundance of majority classes (e.g., RRab and RRc pulsators), yielding robust and well-calibrated posterior probabilities $P(y \mid \mathbf{x})$ across the majority subspace.

The routing logic of the Generalist is intentionally straightforward. For sources arriving directly from the Gatekeeper, the predicted label is assigned as \texttt{Generalist\_Direct}. For sources redirected from the Specialist, the label is assigned identically, but the stage tag \texttt{Rejected\_by\_Spec} is preserved in the output metadata, allowing downstream astrophysical validation to distinguish between confidently classified majority objects and ambiguous candidates that failed the rare-class test. In both cases, a final confidence threshold $\tau_{\mathrm{gen}}$ 
flags low-confidence predictions as \texttt{UNCERTAIN}, signaling that the source warrants manual inspection.

\subsection{The Rejection Fallback Mechanism}
\label{subsec:fallback}

A critical design choice of \texttt{MACCHININOS} is the explicit handling of ambiguous rare candidates. When the Specialist cannot commit to any rare class with 
sufficient confidence, the naive approach would be to assign the most probable rare label regardless. This strategy is statistically dangerous: forcing an uncertain prediction into a rare category inflates the false positive rate and pollutes the output catalogue with spurious rare classifications.

Instead, \texttt{MACCHININOS} implements a \textit{rejection fallback}: sources for which $\max_k P(y=k \mid \mathbf{x}^*, \mathcal{S}) < \tau_{\mathrm{spec}}$ are not discarded, but redirected to the Generalist. The underlying rationale is probabilistic: if the Specialist, trained exclusively on the rare subspace, cannot confidently assign a rare label, the source is more likely a majority-class object that the Gatekeeper misrouted due to its intentionally permissive threshold $\tau_{\mathrm{gate}} = 0.05$. The Generalist, operating on the majority subspace, is then better equipped to resolve the ambiguity.

This asymmetric design creates a deliberate tension between the Gatekeeper and the Specialist: the former casts a wide net to maximise rare-class recall, while the latter acts as a precision filter, returning false alarms to the majority branch. The net effect is a pipeline that simultaneously optimises recall on rare classes and precision on majority classes, without requiring a single model to solve both objectives concurrently.

\subsection{Summary of the Funnel Flow}
\label{subsec:summary}

The complete data flow of \texttt{MACCHININOS} can be summarised as a sequential decision process. Given an input feature vector $\mathbf{x} \in \mathbb{R}^d$, the pipeline proceeds as follows:

\begin{enumerate}
    \item \textbf{Anomaly Gate:} The selected filter (between autoencoder and isolation forest) computes the anomaly score $s(\mathbf{x})$. If $s(\mathbf{x}) > \tau_{\mathrm{filter}}$, the source is flagged as \texttt{ANOMALY} and exits the pipeline.
    
    \item \textbf{Gatekeeper:} The binary macro-classifier estimates $P(\mathrm{Rare} \mid \mathbf{x})$. If $P(\mathrm{Rare} \mid \mathbf{x}) \geq \tau_{\mathrm{gate}}$, the source is routed to the Specialist. Otherwise, it is routed directly to the Generalist (\texttt{Generalist\_Direct}).
    
    \item \textbf{Specialist:} TabPFN estimates $P(y \mid \mathbf{x}^*, \mathcal{S})$ over the rare subspace. If $\max_k P(y=k \mid \mathbf{x}^*, \mathcal{S}) \geq \tau_{\mathrm{spec}}$, the source is classified as \texttt{Confirmed\_Rare}. Otherwise, it is redirected to the Generalist (\texttt{Rejected\_by\_Spec}).
    
    \item \textbf{Generalist:} XGBoost assigns the final majority-class label. If the confidence falls below $\tau_{\mathrm{gen}}$, the prediction is flagged as \texttt{UNCERTAIN} for manual inspection.
\end{enumerate}

Table~\ref{tab:routing_summary} summarises the possible output states of the pipeline, their associated stage tags, and their astrophysical interpretation.

\begin{table*}[!ht]
\centering
\caption{Summary of \texttt{MACCHININOS} output states.}
\label{tab:routing_summary}
\begin{tabular}{llll}
\hline\hline
Status & Stage & Label & Interpretation \\
\hline
\texttt{ANOMALY} & \texttt{Filter} & None & 
    Instrumental artifact or corrupted feature vector \\
\texttt{OK} & \texttt{Generalist\_Direct} & Majority & 
    Confidently classified majority-class object \\
\texttt{OK} & \texttt{Confirmed\_Rare} & Rare & 
    Specialist-confirmed rare pulsator \\
\texttt{OK} & \texttt{Rejected\_by\_Spec} & Majority & 
    Ambiguous candidate, reassigned to majority class \\
\texttt{UNCERTAIN} & Any & Any & 
    Low-confidence prediction, manual inspection advised \\
\hline
\end{tabular}
\end{table*}

%%%%%%%%%%%%%%%%%%%%%%%%%%%%%%%%%%%%%%%%%%%%%%%%%%%%%%%%%%%%%%
% ============================================================
\section{Experimental Validation and Metrics}
\label{sec:validation}
% ============================================================
 We evaluate MACCHININOS along four complementary axes: (i)~a flat-classifier baseline comparison, (ii)~a threshold sensitivity analysis of the Specialist operating point, (iii)~a per-stage cascade breakdown with contaminant rejection accounting, and (iv)~an end-to-end source accounting of the 7.26M-source {\it Gaia}~DR4 catalog. The selection of the anomaly filter, which is a model-selection step rather than a result, is reported in Appendix~\ref{sec:ae}. All experiments use identical training data, the same 80/20 stratified split, and MinMax normalisation. Two model variants are evaluated throughout: the \emph{Full} model trained on 17 Fourier-photometric features and the \emph{Light} model trained on 13 features, which excludes the third-order terms $\phi_{31}$, $\epsilon_{\phi_{31}}$, $R_{31}$, and $e_{R_{31}}$.

% ------------------------------------------------------------
\subsection{Baseline Comparison}
\label{sec:baseline}
% ------------------------------------------------------------

To contextualise the funnel's performance we train four flat classifiers on the same
data and the same split: a Random Forest (RF, $n_{\text{trees}}=100$), a Balanced
Random Forest \citep[BRF, $n_{\text{trees}}=100$;][]{chen2004using}, an Extreme
Gradient Boosting classifier \citep[XGBoost, $n_{\text{trees}}=100$;][]{chen2015xgboost}
with balanced sample weights, and a Multi-Layer Perceptron \citep[MLP, hidden layers
$(64, 32)$, ReLU;][]{glorot2011deep} without explicit class reweighting, all in their
\textsc{scikit-learn} and \textsc{imbalanced-learn} implementations. Because the rare
sub-types represent less than $0.4\%$ of the training set, they are merged into a single
\textsc{all rares} pseudo-class before training and evaluation. Both pipelines discard
every source with a missing or non-finite value among the required features before
splitting, so the held-out test set is identical row-for-row between
\texttt{MACCHININOS} and each baseline. Performance is reported as precision and recall
rather than as a single $F_1$: in a survey context \textit{recall} is the completeness
of the rare sample and \textit{precision} its purity, and both are required for a
usable catalogue.

\begin{figure*}[htbp]
    \centering
    \includegraphics[width=0.8\linewidth]{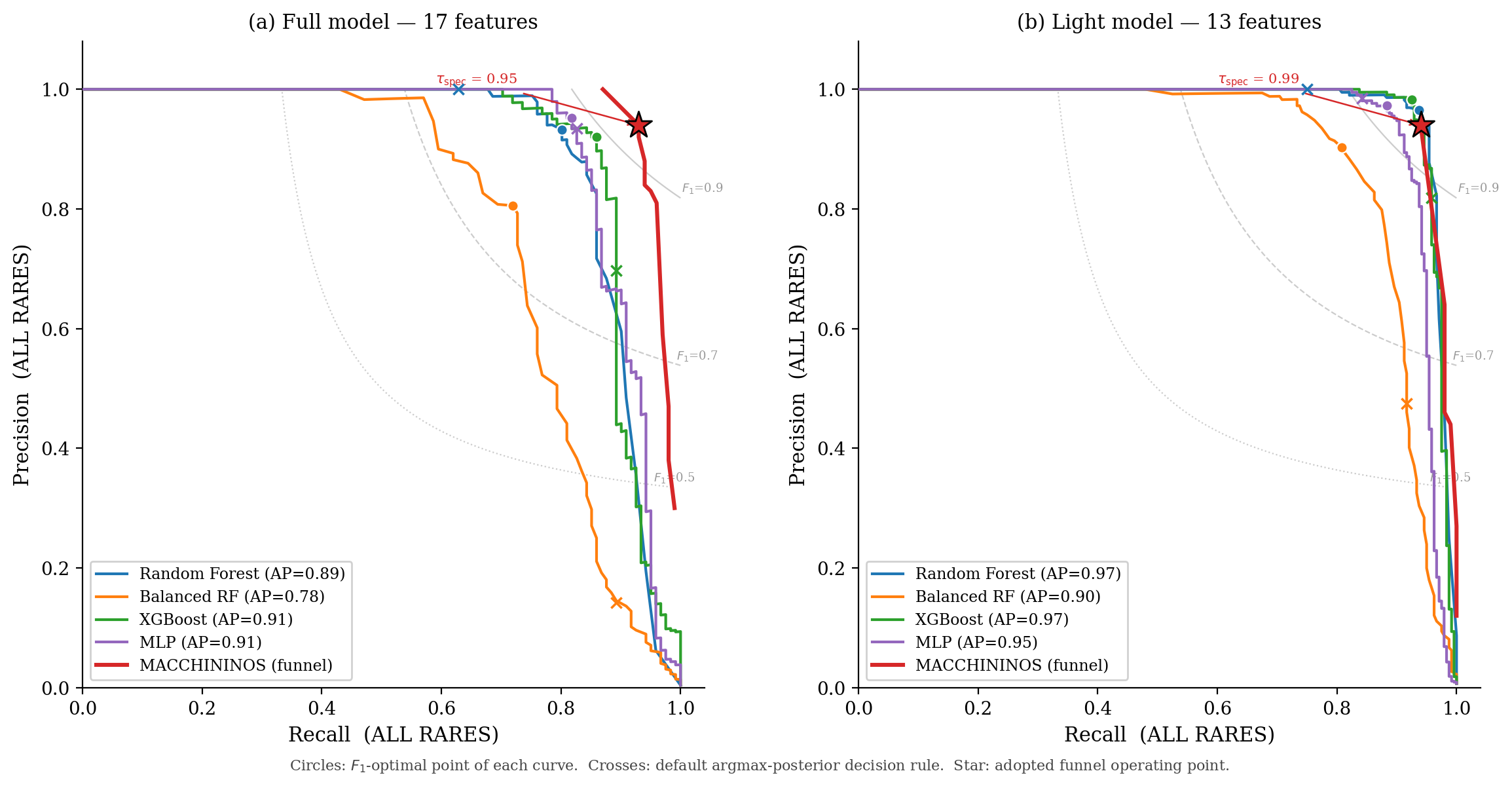}
    \caption{Precision--recall curves on the \textsc{all rares} class for four flat classifiers and the \texttt{MACCHININOS} funnel, Full (a) and Light (b). Baseline curves sweep the decision threshold on the rare-class posterior and are labelled with their average precision; circles mark their $F_1$-optimal point, crosses the default \textit{argmax} rule. The funnel is the trajectory of $\tau_{\mathrm{spec}}$ at fixed $\tau_{\mathrm{gate}} = 0.05$, the star its adopted operating point; no AP is quoted for it, as the cascade defines no single ranking score. Dashed contours are iso-$F_1$ lines; identical data and split throughout.}
    \label{fig:baseline}
\end{figure*}

Figure~\ref{fig:baseline} compares the models as full precision--recall curves rather than as single operating points. The position of a flat classifier in the precision--recall plane is not a property of the model alone but of the decision rule applied to its posterior: the default \textit{argmax} rule is one choice out of a continuum, and on a class accounting for less than $0.4\%$ of the sample it is a
particularly arbitrary one. Sweeping the decision threshold of each flat classifier over its rare-class posterior removes the ambiguity, so that the funnel is judged against the best each baseline can achieve rather than against an arbitrary default.
This comparison isolates the classification stage: the baselines are trained and evaluated on the contaminant-free sample of verified RRLs, and therefore measure sub-type assignment given that a source is an RR~Lyrae, not the two further functions the cascade performs, rejecting non-RRL contaminants (Sect.~\ref{sec:cascade}) and abstaining on ambiguous objects (Sect.~\ref{subsec:fallback}). The four flat classifiers populate a trade-off locus: configurations that push recall upward (BRF, XGBoost) do so at a steep precision cost, while precision-oriented settings (RF) leave a large fraction of rare pulsators unrecovered. This is the expected behaviour of a single global decision boundary under severe class imbalance: precision and recall on the minority class are coupled through one threshold and cannot be raised jointly by tuning it alone.

\begin{itemize}
    \item \textbf{Random Forest.}  RF achieves near-perfect precision ($P = 1.00$) but limited recall ($R = 0.63$, Full; $R = 0.75$, Light), missing roughly one third of rare pulsators.
    \item \textbf{Balanced Random Forest.}  BRF recovers more rare examples ($R \sim 0.90$) at the cost of very low precision ($P = 0.14$, Full; $P = 0.48$, Light), producing a catalog with an unacceptably high false-positive rate.
    \item \textbf{XGBoost.}  Gradient boosting improves recall at moderate precision ($P = 0.70$, $R = 0.89$, Full; $P = 0.82$, $R = 0.96$, Light), but still operates on the same precision--recall trade-off surface.
    \item \textbf{MLP.}  The neural network achieves the best flat-classifier balance ($P = 0.93$, $R = 0.83$, Full; $P = 0.99$, $R = 0.84$, Light), yet cannot simultaneously reach high precision \emph{and} high recall.

    \item \textbf{MACCHININOS.} The funnel reaches $P = R = 0.94$ on both variants. The cascade decouples the two objectives, the Gatekeeper securing recall and the Specialist restoring precision downstream, and the benefit of that separation tracks the severity of the class imbalance rather than the size of the feature set. On the Full variant, where the merged rare class is only $0.39\%$ of the training split, the funnel recovers 113 of the 121 rare test sources against 104 for the best flat classifier at its own $F_1$-optimal threshold (XGBoost), halving the losses from 17 to 8 at comparable false-positive counts. On the Light variant the reduced feature set retains twice as many rare examples (958 against 483) and the rare prior rises to $0.68\%$: the task is less imbalanced and the flat classifiers close the gap, XGBoost and the Random Forest missing 18 and 15 rare sources against 14 for the cascade, a difference the 240 rare objects available cannot resolve. The funnel is almost insensitive to this change of regime ($F_1 = 0.938 \rightarrow 0.942$) whereas the flat models gain between $0.05$ and $0.09$: what the hierarchy buys is robustness to extreme imbalance rather than raw performance, and it does so at no cost to the majority classes ($99.9\%$ recall on both RRab and RRc).
\end{itemize}

Two qualifications frame this comparison. First, both the funnel's
$\tau_{\mathrm{spec}}$ and the $F_1$-optimal thresholds of the baselines are selected
on the held-out test set; the comparison is symmetric in this respect, but all quoted
operating points should be read as optimistic estimates. Second, a flat classifier that matches the cascade on sub-type assignment does not thereby replace it in deployment: trained on RRLs alone, it has no mechanism to reject the eclipsing binaries and Cepheids that populate the candidate catalogue, and no way to abstain when the evidence is insufficient. The $99.8\%$ contaminant rejection reported in
Sect.~\ref{sec:cascade} is a property of the anomaly gate and of the cascade as a
whole, not of the sub-type classifier in isolation.

% ------------------------------------------------------------
\subsection{Threshold Sensitivity and Operating Point Selection}
\label{sec:threshold}
% ------------------------------------------------------------

The Specialist confidence threshold $\tau_{\text{spec}}$ is the primary control knob for trading precision against recall in the MACCHININOS funnel. Unlike flat classifiers whose operating point is fixed by a single decision boundary, the cascade decouples the two objectives: $\tau_{\text{gate}}$ governs recall (how many candidates reach the Specialist) while $\tau_{\text{spec}}$ governs precision independently.

\begin{figure*}[htbp]
    \centering
    \includegraphics[width=0.8\linewidth]{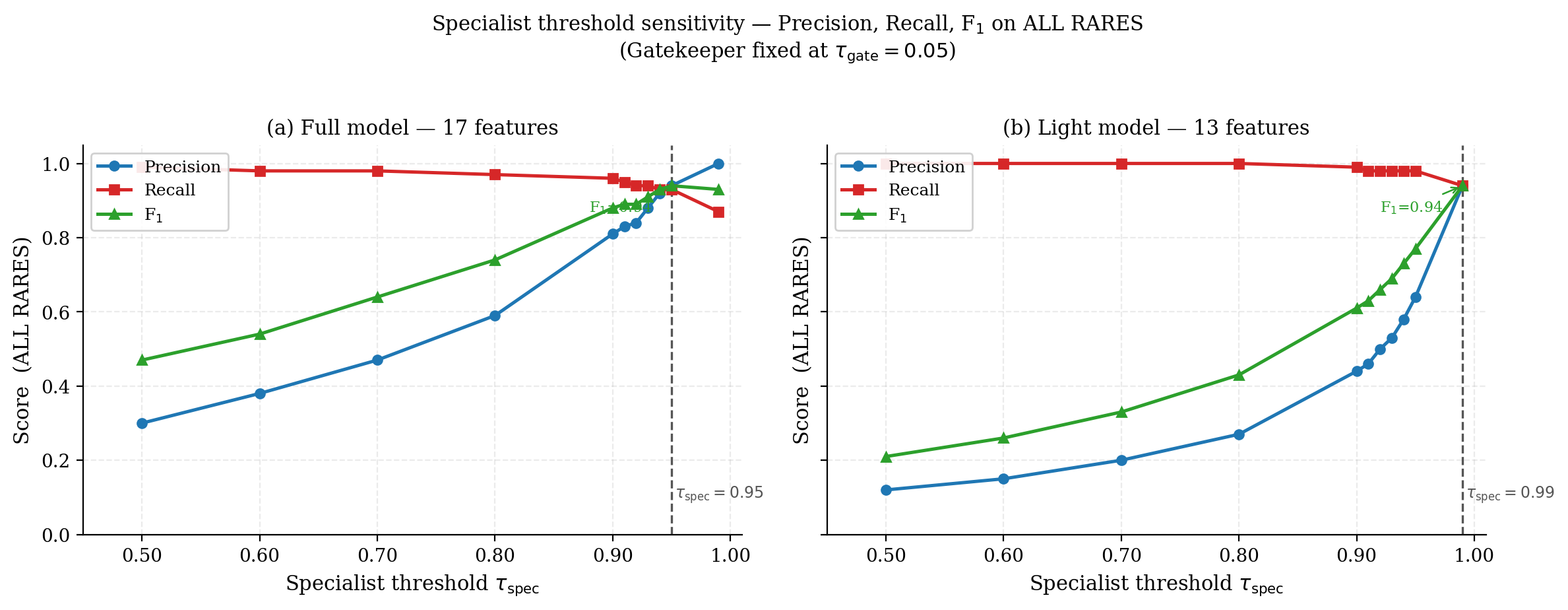}
    \caption{Precision (circles), Recall (squares), and $F_1$ (triangles) on the \textsc{all rares} class as a function of the Specialist threshold $\tau_{\text{spec}}$, for the Full~(a) and Light~(b) model variants. The Gatekeeper is fixed at $\tau_{\text{gate}} = 0.05$. Dashed vertical lines mark the $F_1$-optimal operating points ($\tau_{\text{spec}}^{*} = 0.95$ and $0.99$, respectively).}
    \label{fig:threshold}
\end{figure*}

Figure~\ref{fig:threshold} sweeps $\tau_{\text{spec}}$ over $[0.50, 0.99]$ with the Gatekeeper fixed at $\tau_{\text{gate}} = 0.05$. Four features are notable.

\begin{itemize}
    \item \textbf{Recall plateau.}  For both variants recall is nearly flat across the full range: once a rare source passes the Gatekeeper it is unlikely to be rejected even at the most stringent Specialist threshold, confirming that recall is architecturally locked by $\tau_{\text{gate}}$.
    \item \textbf{Precision monotonically increases.}  Higher $\tau_{\text{spec}}$ demands stronger in-context evidence before a rare confirmation, progressively reducing false positives.
    \item \textbf{Full vs.\ Light asymmetry.}  The Full model reaches $P = 0.94$ already at $\tau_{\text{spec}} = 0.95$, whereas the Light model requires $\tau_{\text{spec}} = 0.99$. The four additional Fourier terms ($\phi_{31}$, $R_{31}$ and their errors) provide discriminating power that allows the Specialist to assign calibrated high-confidence classifications earlier; without them, a harder gate is needed to achieve equivalent purity. This asymmetry also explains the sharp non-linearity in the Light precision curve: between $\tau = 0.95$ and $\tau = 0.99$, precision leaps from $0.64$ to $0.94$.
    \item \textbf{Optimal thresholds.}  $F_1$ is maximised at $\tau_{\text{spec}}^{*} = 0.95$ (Full, $F_1 = 0.94$) and $\tau_{\text{spec}}^{*} = 0.99$ (Light, $F_1 = 0.94$), both yielding $P = R = 0.94$. These thresholds are used in all subsequent analyses.
\end{itemize}

The two remaining thresholds are fixed by design rather than optimised. The Gatekeeper threshold $\tau_{\text{gate}} = 0.05$ is set to guarantee $R_{\text{gate}} = 1.00$: at this value all 121 (Full) and 240 (Light) rare sources in the held-out set pass the Gatekeeper unblocked (Table~\ref{tab:cascade_stars}), ensuring no rare pulsator is discarded before the Specialist can examine it. Raising $\tau_{\text{gate}}$ would trade recall for a smaller Specialist input, undermining the architectural guarantee that the funnel does not lose rare stars at the routing stage. The AE threshold $\tau$ is set at the 95th percentile of the training reconstruction error, conservatively accepting $\sim\!95\%$ of inliers while excluding the most atypical light curves before classification.

% ------------------------------------------------------------
\subsection{Pipeline Cascade Analysis and Contaminant Rejection}
\label{sec:cascade}
% ------------------------------------------------------------

Tables~\ref{tab:cascade_stars} and~\ref{tab:cascade_cont} quantify the per-stage behaviour of the funnel on the held-out test set and on the catalogued contaminant set at the optimal thresholds selected in Section~\ref{sec:threshold}. Table~\ref{tab:cascade_stars} traces the flow of test-set sources. The Gatekeeper forwards all rare sources to the Specialist without exception ($R_{\text{gate}} = 1.00$ for both variants) while routing $62\%$--$65\%$ of ordinary RRab/RRc directly to the Generalist. This deliberate over-sensitivity is the architectural mechanism by which the funnel decouples recall from precision: the Specialist receives a heavily diluted candidate set (11\,933 samples of which only 121 are genuine rares for the Full model) and eliminates $99.9\%$ of the false positives passed by the Gatekeeper, reducing the FP count from 11\,812 to 7 (Full) and from 12\,340 to 14 (Light). The Generalist classifies all remaining RRab/RRc with $F_1 = 1.00$.
\begin{table}[htbp]
  \centering
  \caption{Per-stage breakdown on the 20\% held-out test set at optimal Specialist thresholds ($\tau_{\text{spec}}^{*}=0.95$ for Full; $0.99$ for Light). $R_{\text{gate}}$ is Gatekeeper recall for rare sources; FP$_{\text{gate}}$ counts ordinary sources forwarded to the Specialist.}
  \label{tab:cascade_stars}
  \small
  \resizebox{\columnwidth}{!}{%
  \begin{tabular}{lrr}
  \toprule
  & \textbf{Full} & \textbf{Light} \\
  \midrule
  Test-set size                                         & 31\,298 & 35\,333 \\
  \quad Rare sources                                    &    121 &    240 \\
  \quad Ordinary (RRab $+$ RRc)                         & 31\,177 & 35\,093 \\
  \addlinespace
  \textit{Gatekeeper} ($\tau_{\text{gate}} = 0.05$) & & \\
  \quad Rares $\to$ Specialist ($R_{\text{gate}}$)      & 121/121 (100\%) & 240/240 (100\%) \\
  \quad FP$_{\text{gate}}$ $\to$ Specialist             & 11\,812 (37.9\%) & 12\,340 (35.2\%) \\
  \quad Ordinary $\to$ Generalist                       & 19\,365 (62.1\%) & 22\,753 (64.8\%) \\
  \addlinespace
  \textit{Specialist} ($\tau_{\text{spec}}^{*}$) & & \\
  \quad Confirmed rares (TP)                            & 113/121 (93.4\%) & 226/240 (94.2\%) \\
  \quad FP removed                                      & 11\,805/11\,812 (99.9\%) & 12\,326/12\,340 (99.9\%) \\
  \quad Surviving FP                                    & 7  & 14 \\
  \addlinespace
  \textit{Generalist} & & \\
  \quad RRab $F_1$                                      & 1.00 & 0.99 \\
  \quad RRc $F_1$                                       & 1.00 & 1.00 \\
  \bottomrule
  \end{tabular}
  }
\end{table}
Table~\ref{tab:cascade_cont} reports the fate of the contaminant set (1\,328 sources for Full; 4\,622 for Light) at $\tau_{\text{spec}} = 0.90$. The Autoencoder is the dominant rejection stage, blocking $91.3\%$ and $90.5\%$ of contaminants at the first gate. Of those that pass the AE, the Gatekeeper routes roughly half to the Specialist and the remainder to the Generalist where they are silently absorbed as ordinary RRab/RRc. The Specialist eliminates all forwarded contaminants in the Full model ($100\%$); in the Light model, 7 of 4\,622 contaminants ($0.2\%$) survive all stages, with the overall pipeline contaminant rejection rate exceeding $99.8\%$ in both variants.

\begin{table}[htbp]
  \centering
  \caption{Contaminant rejection at each pipeline stage (1\,328 contaminants for Full; 4\,622 for Light; Specialist evaluated at $\tau_{\text{spec}} = 0.90$). Percentages in AE and overall rows are relative to the total input; Gatekeeper percentages are relative to sources passing the AE.}
  \label{tab:cascade_cont}
  \small
  \resizebox{\columnwidth}{!}{%
  \begin{tabular}{lrr}
  \toprule
  & \textbf{Full} & \textbf{Light} \\
  \midrule
  Input contaminants                       & 1\,328       & 4\,622       \\
  \addlinespace
  \textit{AE filter} & & \\
  \quad Rejected by AE                     & 1\,212 (91.3\%) & 4\,185 (90.5\%) \\
  \quad Pass AE                            &   116 ~~(8.7\%) &   437 ~~(9.5\%) \\
  \addlinespace
  \textit{Gatekeeper} (of AE survivors) & & \\
  \quad $\to$ Generalist                   &  58 (50.0\%) &  193 (44.2\%) \\
  \quad $\to$ Specialist                   &  58 (50.0\%) &  244 (55.8\%) \\
  \addlinespace
  \textit{Specialist} & & \\
  \quad Correctly rejected                 & 58/58 (100\%) & 237/244 (97.1\%) \\
  \quad Surviving (false positives)        & 0 ~~(0.0\%)   & 7 ~~~~(0.2\%) \\
  \addlinespace
  \textit{Overall pipeline rejection}      & 1\,328/1\,328 (100.0\%) & 4\,615/4\,622 (99.8\%) \\
  \bottomrule
  \end{tabular}
  }%
\end{table}

% ------------------------------------------------------------
\subsection{End-to-End Source Accounting}
\label{sec:flow}
% ------------------------------------------------------------
Table~\ref{tab:flow} illustrates the outcome for all 7\,258\,025 {\it Gaia}~DR4 sources as they traverse the pipeline.  A common set of 200\,065 sources is blacklisted before inference (188\,126 training examples and 11\,939 catalogued contaminants). These sources already carry a verified sub-type classification and are propagated
unchanged to the output; excluding them from inference prevents label leakage into
the statistics reported below and avoids redundant computation. All figures quoted
in this section therefore refer to the 7\,057\,960 sources for which no prior
verified classification was available.

\begin{table}[htbp]
  \centering
  \caption{Source accounting across all pipeline stages for the Full and Light model variants applied to the 7.26M-source {\it Gaia}~DR4 catalog. Percentages in the \emph{Feature check} and \emph{AE filter} rows are relative to the post-blacklist count (7\,057\,960); percentages in subsequent rows are relative to the count at the preceding stage. The Light branch is applied only where the Full feature set is unavailable; the 118\,373 sources already classified by the Full branch are therefore skipped rather than reprocessed.}
  \label{tab:flow}
  \small
  \resizebox{\columnwidth}{!}{%
  \begin{tabular}{lrrrr}
  \toprule
  \textbf{Stage} &
    \multicolumn{2}{c}{\textbf{Full (17 feat.)}} &
    \multicolumn{2}{c}{\textbf{Light (13 feat.)}} \\
  \cmidrule(lr){2-3}\cmidrule(lr){4-5}
   & \textit{N} & \textit{\%} & \textit{N} & \textit{\%} \\
  \midrule
  Input catalog          & 7\,258\,025 &        & 7\,258\,025 &        \\
  Blacklisted            &   200\,065 &  2.8\% &   200\,065 &  2.8\% \\
  \addlinespace
  \textit{Feature check} \\
  \quad NaN-filtered     & 6\,939\,587 & 98.3\% & 6\,153\,304 & 87.2\% \\
  \quad Already classified by Full & --- & --- & 118\,373 & 1.7\% \\
  \quad Valid (enter AE) &   118\,373 &  1.7\% &   786\,283 & 11.1\% \\
  \addlinespace
  \textit{AE filter} ($\tau$) \\
  \quad ANOMALY rejected &    95\,529 & 80.7\% &   774\,486 & 98.5\% \\
  \quad Pass AE          &    22\,844 & 19.3\% &    11\,797 &  1.5\% \\
  \addlinespace
  \textit{Gatekeeper (Balanced RF)} \\
  \quad Direct to Generalist &  10\,834 & 47.4\% &  2\,830 & 24.0\% \\
  \quad To Specialist        &  12\,010 & 52.6\% &  8\,967 & 76.0\% \\
  \addlinespace
  \textit{Specialist (TabPFN)} \\
  \quad Confirmed rare   &       126 &  1.0\% &      164 &  1.8\% \\
  \quad Fallback to Gen. &    11\,884 & 99.0\% &    8\,803 & 98.2\% \\
  \addlinespace
  \textit{Final catalogue} \\
  \quad RRab             &    18\,606 & 81.4\% &    6\,528 & 55.3\% \\
  \quad RRc              &     4\,112 & 18.0\% &    5\,105 & 43.3\% \\
  \quad RRd              &       126 &  0.6\% &      164 &  1.4\% \\
  \bottomrule
  \end{tabular}
  }
\end{table}

The most striking difference between variants is at the feature-check stage: removing $\phi_{31}$, $\epsilon_{\phi_{31}}$, $R_{31}$, $e_{R_{31}}$ increases the fraction of sources with complete features from 1.7\% to 12.8\% of the post-blacklist sample (904\,656 sources), a factor of~$7.6\times$. Of these, 786\,283 actually enter the Light Autoencoder, the remaining 118\,373 having already been classified by the Full branch. However, the Light AE rejects 98.5\% of those as anomalies (vs 80.7\% for Full), leaving a comparable number of sources for classification ($11{\,}797$ vs $22{\,}844$).  The Gatekeeper routes a larger fraction to the Specialist in the Light model (76.0\% vs 52.6\%), reflecting greater classifier uncertainty without the Fourier discriminants.  The final class mix shifts substantially: RRc rises from 18\% to 43\% of the output, while the RRd count grows only mildly in absolute terms (164 vs 126, i.e.\ $+30\%$) but more than doubles as a fraction of the classified sample (1.4\% vs 0.6\%), consistent with the higher Specialist recall observed in the baseline experiments (Sect.~\ref{sec:baseline}).

%%%%%%%%%%%%%%%%%%%%%%%%%%%%%%%%%%%%%%%%%%%%%%%%%%%%%%%%%%%%%%
\section{Astrophysical Validation and Discussion}\label{sec:astro_validation}

\begin{figure*}[htbp]
    \centering
    \includegraphics[width=0.40\textwidth]{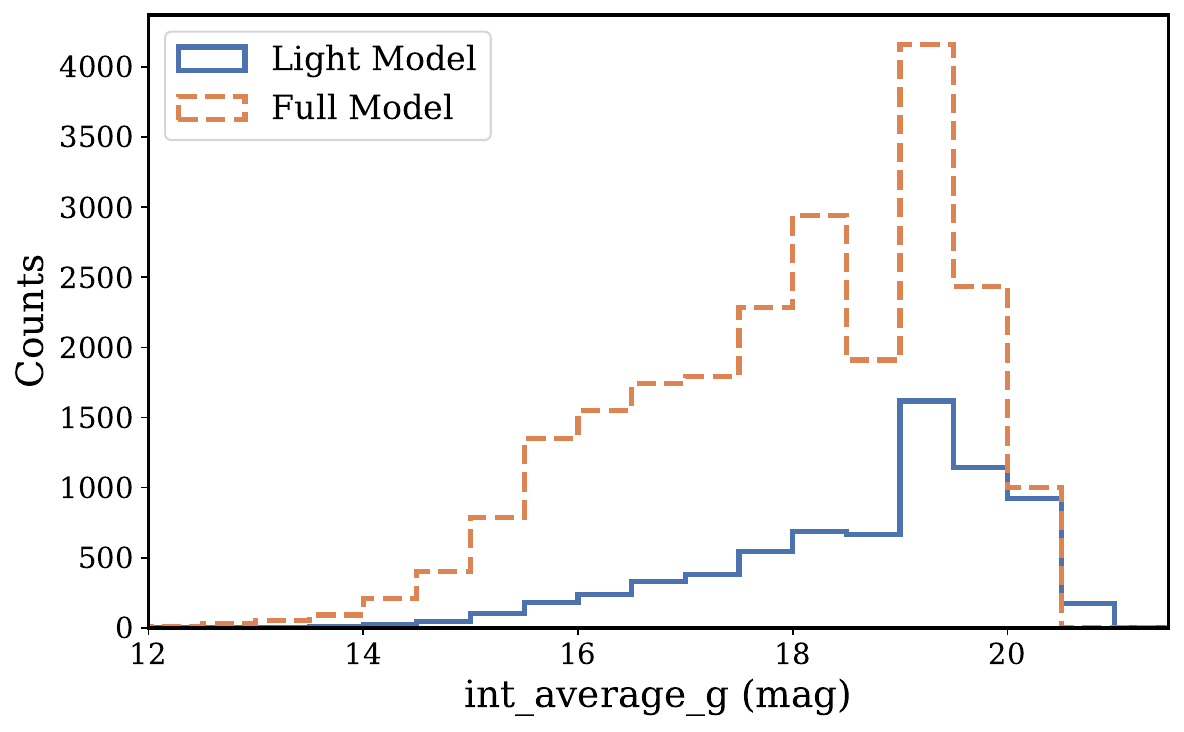}
    \includegraphics[width=0.40\textwidth]{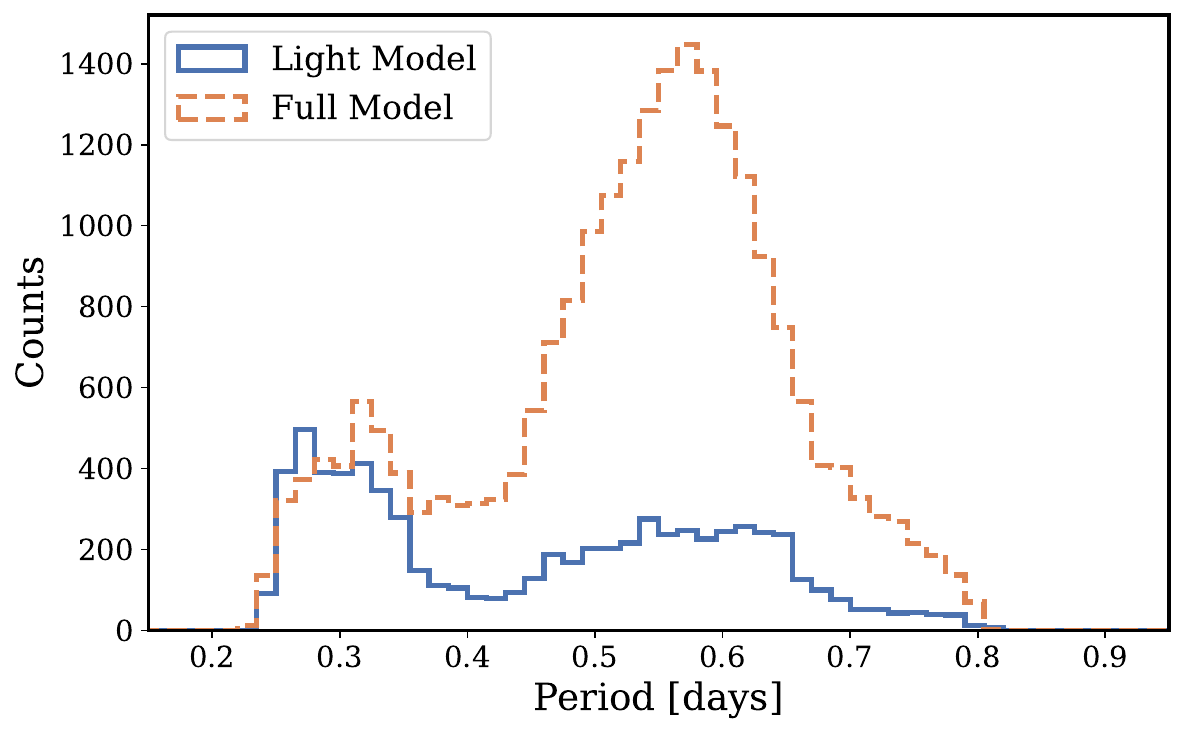}
    \caption{Pulsation %ng 
    and photometric properties of the confirmed RRL %stars 
    sample.
\textit{Left panel}: Distribution of the intensity-averaged $G$-band magnitudes  (\texttt{int\_average\_g}).
\textit{Right panel}: Distribution of the primary pulsation periods.
In both panels, the blue solid line and the orange dashed line represent the Light Model and the Full Model subsamples, respectively.}
    \label{fig:newrrls_istog}
\end{figure*}

\begin{figure*}[htbp]
    \centering
        \includegraphics[width=0.78\textwidth]{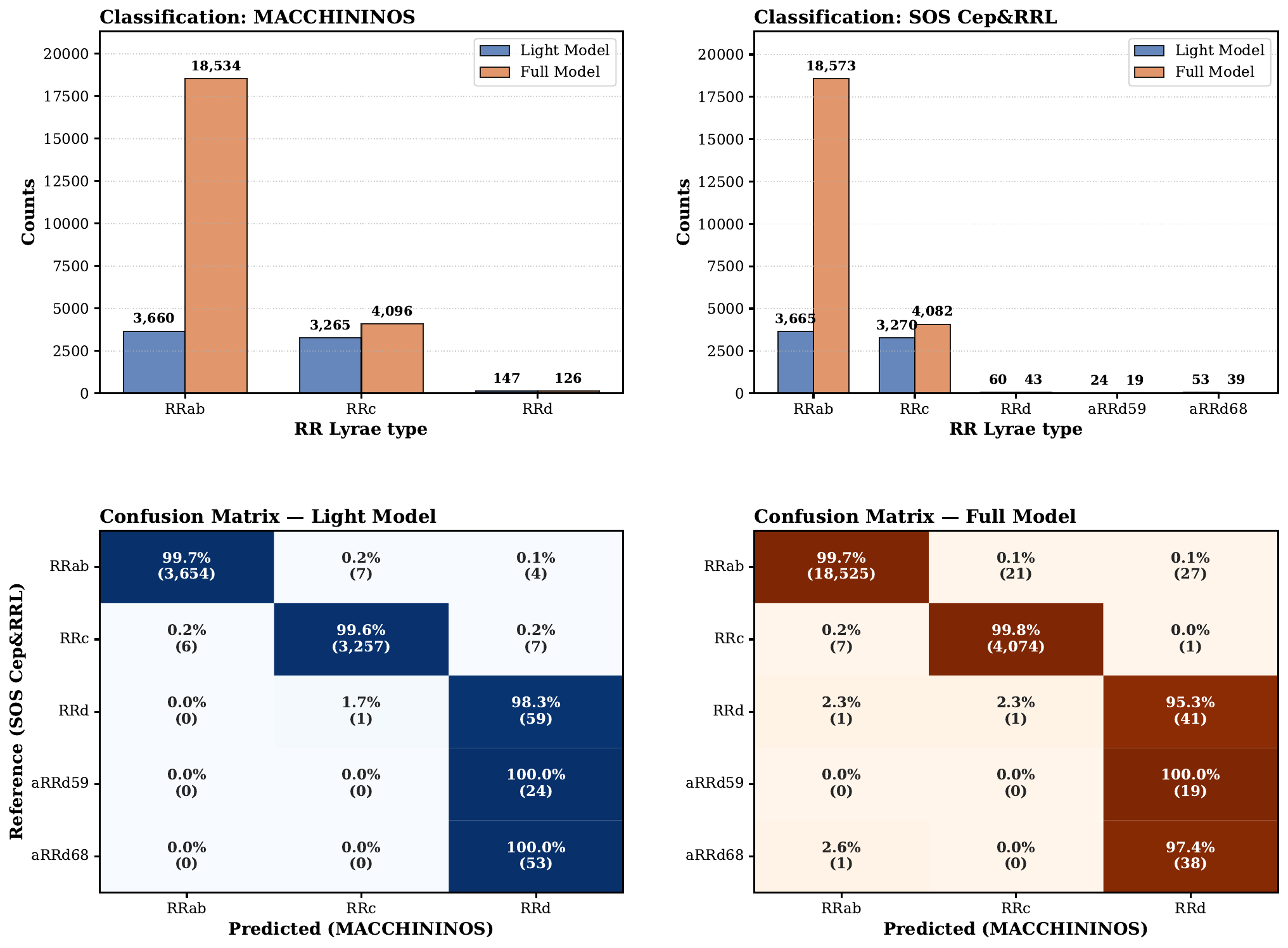}
    \caption{
\textit{Upper panels}: Comparison of the classified RR Lyrae subtypes from this work (RRab, RRc, and RRd; left) and the {\it Gaia} SOS Cep\&RRL pipeline (RRab, RRc, RRd, aRRd59, and aRRd68; right), contrasting the Light Model (blue) and the Full Model (orange). \textit{Lower panels}: Confusion matrices comparing the subtype classifications between the SOS pipeline and this work for the Light Model (\textit{left}) and the Full Model (\textit{right}).}
    \label{fig:newrrls_confrontotipi}
\end{figure*}

In this section, we discuss %show
the astrophysical validity of the sources classified as RRLs by our ML pipeline. The total sample, combining both the Light and Full models, %includes 
consists of 34\,641 sources. To clean the sample from potential contaminants, these sources were filtered  
by applying a validation procedure %general validation process, which was 
based on all-sky Period–Wesenheit (PW) relations,  and PW relations for specific regions of the sky, such as the Large and Small Magellanic Clouds (LMC and SMC, respectively). This validation process is described in detail in \citet{DR4-DPACP-274}, which presents the \textit{Gaia} DR4 catalog of RRLs. After this filtering process, the final clean sample contains 29\,828 confirmed RR Lyrae stars (22\,756 from the Full model and 7\,072 from the Light model).  
To check the overall performance and consistency of the classification, we analyze the %structural
characteristic properties of the selected candidates, focusing on their period and magnitude distributions and their subtype fractions comparing the outputs of the two primary algorithmic configurations: the Full Model and the Light Model. All these diagnostic distributions are combined into Fig.s~\ref{fig:newrrls_istog} and~\ref{fig:newrrls_confrontotipi}. 
The left panel of Fig.~\ref{fig:newrrls_istog} shows the intensity-averaged $G$-band magnitude distribution (\texttt{int\_average\_g}) for both model configurations. This diagram reveals the complementary nature of our hierarchical pipeline. The Full Model operates with high efficiency in the bright and intermediate magnitude regimes ($G \lesssim 18.5$~mag), where high-quality multi-band photometry and well-defined Fourier %coefficients
parameters are available. Conversely, the Light Model shows its strengths in the fainter regime ($G \gtrsim 18.5$~mag), where larger photometric errors often lead to incomplete feature extraction. This behavior demonstrates that the inclusion of a simplified model branch is crucial for maintaining high completeness at faint magnitudes, allowing us to retain valuable candidates in the distant Galactic halo or heavily dust-obscured regions such as the Galactic disc and bulge that would otherwise be lost.
The right panel of Fig.~\ref{fig:newrrls_istog} presents the period distribution for the stars classified as RRLs by the Full and Light Models. As expected, the Full Model identifies a larger fraction of RRab, whereas the Light Model recovers a higher proportion of RRc. This reflects the structural differences in their light curves: the asymmetric, sawtooth shape of RRab light curves requires higher-order Fourier harmonics to be fully characterized, making them ideal targets for the Full Model. In contrast, the more sinusoidal light curves of RRc stars can be effectively captured using a reduced number %set 
of harmonics, allowing the Light Model to reliably classify them even when high-order Fourier parameters are missing or noisy. The left panels of Fig.~\ref{fig:newrrls_confrontotipi} present the census of the classified population across the three main RRL subtypes: RRab, RRc, and double-mode oscillators, RRd. As mentioned in Sect.~\ref{sec:methodology}, anomalous double-mode stars (aRRd59 and aRRd68) have been integrated into the RRd class. The distribution highlights a strong consistency between the two models, with RRab and RRc variables representing the vast majority of the candidates, followed by a smaller fraction of RRd stars, in agreement with the relative proportions present in our training set. However, the Light Model plays a crucial role in recovering candidates, particularly within the RRc subtype. Because RRc light curves are more symmetric and sinusoidal, their higher-order Fourier parameters (such as $\phi_{31}$ and $R_{31}$) are often poorly constrained or missing in fainter or noisier sources. While the Full Model excludes these sources due to missing third-order coefficients, the Light Model successfully classifies them using lower-order parameters ($\phi_{21}$ and $R_{21}$), significantly improving the completeness of the RRc sample.

The upper panels of Fig.~\ref{fig:newrrls_confrontotipi} compare our classifications with the {\it Gaia} SOS Cep\&RRL pipeline, with the lower panels showing the corresponding confusion matrices. For single-mode pulsators, both models exhibit excellent agreement with the SOS results. In the Full Model, $99.7\%$ of the RRab stars (18\,525 sources) and $99.8\%$ of the RRc stars (4\,074 sources) are correctly recovered. Similarly, the Light Model achieves $99.7\%$ (3\,654 stars) and $99.6\%$ (3\,257 stars) agreement for RRab and RRc stars, respectively. Furthermore, both models demonstrate strong performance in classifying double-mode and anomalous pulsators as RRd stars. The Full Model correctly identifies $95.3\%$ of the SOS RRd stars ($41/43$), $100.0\%$ of the aRRd59 ($19/19$), and $97.4\%$ of the aRRd68 ($38/39$) sources. Similarly, the Light Model classifies as RRd $98.3\%$ of the SOS RRd stars ($59/60$), $100.0\%$ of the aRRd59 ($24/24$), and $100.0\%$ of the aRRd68 ($53/53$) targets, confirming that grouping the anomalous double-mode subtypes under the general RRd label is robustly supported across both model architectures. To verify the quality of our classification, we have cross-matched our initial sample of 29\,828 RRL candidates (22\,756 from the Full Model and 7\,072 from the Light Model) with established literature catalogs from various surveys and previous {\it Gaia} releases. A total of 21\,987 sources ($73.7\%$; 17\,719 in the Full Model and 4\,268 in the Light Model) were confirmed as known RRLs, while the remaining 7\,841 stars ($26.3\%$; 5\,037 in the Full Model and 2\,804 in the Light Model) represent potential new discoveries. All these candidates are included in the upcoming {\it Gaia} DR4 \texttt{vari\_rrlyrae} catalog, presented in \citet{DR4-DPACP-274}. Comparing our literature-matched sample with the official {\it Gaia} DR3 \texttt{vari\_rrlyrae} table shows that only 5\,772 stars (4\,627 in the Full Model and 1\,145 in the Light Model) were previously published. The remaining 16,215 literature-confirmed RRLs (13\,092 in the Full Model and 3\,123 in the Light Model) were present in the general {\it Gaia} DR3 \texttt{vari\_classifier} table, but had been excluded from the  {\it Gaia} DR3 \texttt{vari\_rrlyrae} table. Independently of our validation procedure for known RRLs that included these sources in DR4, \texttt{MACCHININOS} successfully recovers and confirms these targets, demonstrating the model's reliability in identifying true RRLs. 

\begin{figure*}[htbp]
    \centering
    \includegraphics[width=0.69\textwidth]{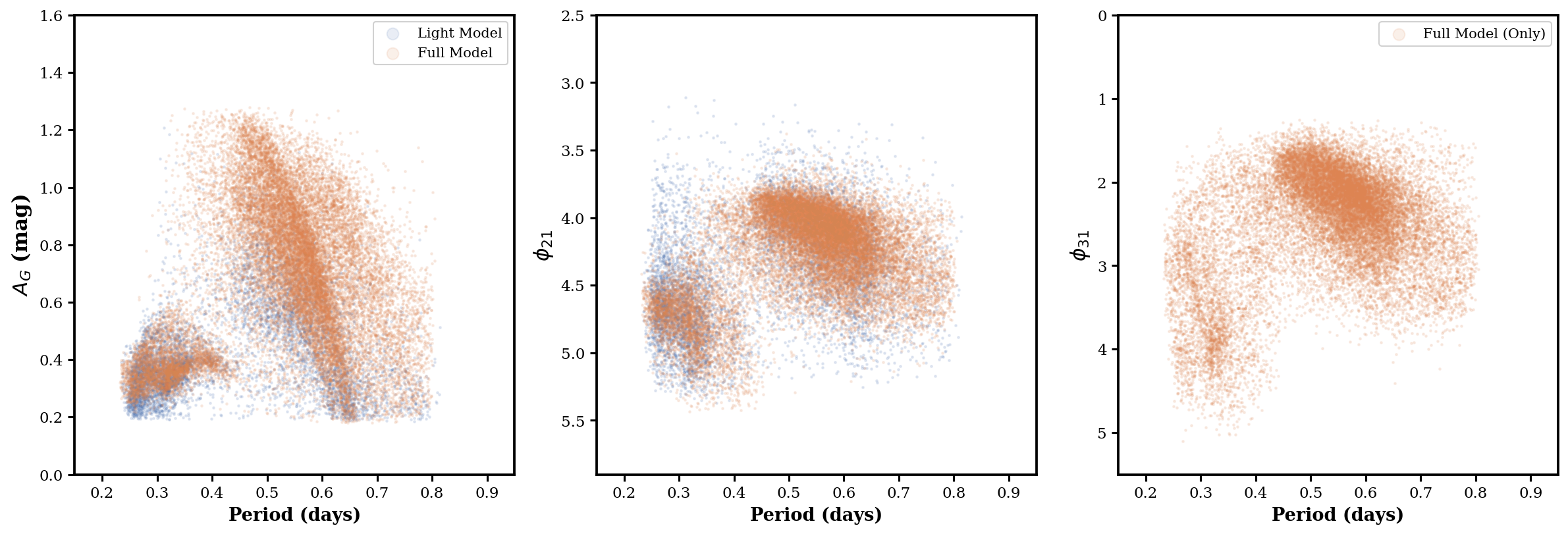}
    \caption{Diagnostic pulsation planes for the selected 29\,828 RRL stars, comparing the performance of the Full Model (orange) and Light Model (blue) branches. \textit{Left panel}: $A_{G}$ (\texttt{peak\_to\_peak\_g}) as a function of Period. \textit{Middle panel}: Fourier phase difference $\phi_{21}$ vs. Period. \textit{Right panel}: Fourier phase difference $\phi_{31}$ vs. Period, populated exclusively by sources processed via the Full Model.
    } %(\texttt{Period}).}
    \label{fig:newrrls_diagplot}
\end{figure*}

Among the sources classified by the two models, only 84 ($0.28\%$) show discrepancies when comparing the predicted class labels of \texttt{MACCHININOS} directly against the automated output of the {\it Gaia} SOS pipeline. Of these, 56 stars have a literature cross-match that provides an independent reference for their classification. To maintain the focus of this work, these misclassified sources are not discussed in detail here; a comprehensive analysis and the full list of these objects are presented in the accompanying technical paper \citep{DR4-DPACP-274}. Figure~\ref{fig:newrrls_diagplot} shows the diagnostic pulsation planes for the 29\,828 RRL candidates, separated into the Full and Light Model outputs. As observed in the training set, the left panel displays the Period--Amplitude (Bailey) diagram, while the middle panel shows the $\phi_{21}$ vs. $P$ Fourier phase difference sequence. In both diagnostic planes, sources from both model branches closely follow the expected empirical RRL distributions, confirming that the Light Model maintains physical consistency despite relying on a reduced feature set. Finally, the right panel displays the $\phi_{31}$ vs. $P$ distribution, which is populated exclusively by Full Model candidates where higher-order Fourier parameters could be reliably determined.

 % ------------------------------------------------------------

% ------------------------------------------------------------
% ------------------------------------------------------------
% ------------------------------------------------------------

%%%%%%%%%%%%%%%%%%%%%%%%%%%%%%%%%%%%%%%%%%%%%%%%%%%%%%%%%%%%%%
\section{Summary and conclusions}
\label{sec:conclusions}
%In this work, 
In this paper we describe \texttt{MACCHININOS}, a hierarchical, routing-based ML pipeline designed to automatically classify RR~Lyrae (RRL) stars and identify their subtypes using tabular data. The pipeline uses a two-branch architecture: a Full Model, which requires higher-order Fourier parameters, and a Light Model, which uses a reduced set of features. This design balances classification accuracy and sample completeness, making it especially effective for faint or noisy sources. Importantly, this pipeline served as a key methodology to support the validation process of the RRL catalog that will be published with {\it Gaia} DR4 and fully described in \citet{DR4-DPACP-274}.
The pipeline is organised as a cascade: an unsupervised Autoencoder discards the feature vectors lying outside the manifold of the verified RRLs, a deliberately permissive Gatekeeper ($\tau_{\mathrm{gate}} = 0.05$) forwards every rare candidate to the Specialist, whose in-context learning restores purity, and ambiguous cases are returned to the Generalist rather than forced into a rare class. This division of labour is what allows the funnel to reach $P = R = 0.94$ on the rare sub-types in both variants, an operating point that, on the Full variant, halves the rare-class losses of four flat classifiers trained on the same data and evaluated each at its own optimal threshold. The margin narrows on the Light variant, where the reduced feature set retains twice as many rare training examples, and the task is correspondingly less imbalanced: the advantage of the hierarchical decomposition is largest precisely where the class prior is most extreme. Beyond sub-type assignment, the cascade rejects the contaminants that a flat classifier trained on RRLs alone has no means to recognise, and abstains on ambiguous objects rather than forcing them into a rare class. The main results of this study show that \texttt{MACCHININOS} acts as an effective automated validation tool downstream of the {\it Gaia} SOS Cep\&RRL pipeline, showing strong agreement with its outputs. For single-mode pulsators, both model branches correctly recover more than $99.6\%$ of the SOS RRab and RRc targets. In addition, classifying anomalous double-mode pulsators (aRRd59 and aRRd68) together with standard RRd stars works extremely well, with the Full and Light Models recovering more than $95\%$ and $98\%$ of these multi-mode targets as RRd, respectively. Cross-matching our initial sample of 29\,828 candidates (22\,756 from the Full Model and 7\,072 from the Light Model) with established literature catalogs—such as OGLE and previous {\it Gaia}  releases—confirms 21\,987 sources ($73.7\%$) as known RRLs. The remaining 7\,841 stars ($26.3\%$) represent potential new discoveries. Interestingly, comparing these literature-confirmed stars with the official {\it Gaia} DR3 RRL table (\texttt{vari\_rrlyrae}) shows that only 5\,772 were previously published. The remaining 16\,215 stars were present in the general {\it Gaia} DR3 \texttt{vari\_classifier} table but missing from the \texttt{vari\_rrlyrae} table. \texttt{MACCHININOS} successfully recovers these targets and places them into their correct subtypes. Physical diagnostics—including the Period--Amplitude (Bailey) diagram and the $\phi_{21}$ and $\phi_{31}$ Fourier phase sequences—further confirm that candidates from both the Full and Light branches closely follow expected empirical RRL trends. This proves that the Light Model maintains high physical accuracy even when higher-order Fourier parameters are missing. Finally, all 29\,828 classified candidates will be included in the upcoming {\it Gaia} DR4 \texttt{vari\_rrlyrae} catalog presented by \citet{DR4-DPACP-274}, significantly improving the completeness of the RRL sample. Overall, the hierarchical approach of \texttt{MACCHININOS} offers an efficient strategy to automate catalog validation and maximize sample completeness. This automated methodology sets a strong foundation for the future final {\it Gaia} data release, DR5, where larger and more complex datasets will benefit from an even more performant validation pipeline.
A natural extension, not available to us here because the pipeline operates
downstream of SOS on tabular parameters rather than on epoch photometry, would be
to resample well-sampled light curves to synthesise additional rare-class examples
for the reduced feature set. Furthermore, this flexible framework can be easily adapted to data from wide-field surveys, such as the Legacy Survey of Space and Time (LSST), recently launched (June 29, 2026) at the Vera Rubin Observatory on Cerro Pachón in Chile, %Vera C. Rubin Observatory (LSST), 
to process and classify the vast quantities of variable stars that the survey will generate during its decade-long campaign to monitor the entire southern sky.

\section*{Data availability}

The \texttt{MACCHININOS} source code is publicly available at
\url{https://github.com/LorenzoMonti/macchininos}. The RR~Lyrae candidates classified
in this work are released as part of the \textit{Gaia}~DR4 \texttt{vari\_rrlyrae}
catalogue \citep{DR4-DPACP-274} and are distributed, together with the underlying
photometric and Fourier parameters, through the \textit{Gaia} archive
(\url{https://gea.esac.esa.int/archive/}). The trained models will be made available
in the same repository upon the public release of \textit{Gaia}~DR4.
%%%%%%%%%%%%%%%%%%%%%%%%%%%%%%%%%%%%%%%%%%%%%%%%%%%%%%%%%%%%%
\begin{acknowledgements}
This work presents results from the European Space Agency (ESA) space mission {\it Gaia}. {\it Gaia} data are being processed by the {\it Gaia} Data Processing and Analysis Consortium (DPAC). Funding for the DPAC is provided by national institutions, in particular the institutions participating in the {\it Gaia} Multilateral Agreement (MLA).
In particular, the Italian participation in DPAC has been supported by Istituto Nazionale di
Astrofisica (INAF) and the Agenzia Spaziale Italiana (ASI) through grants 
%\textcolor{blue}{ (LM to GC: Ialian part updated as requested} 
I/037/08/0,  I/058/10/0,  2014-025-R.0, 2014-025-R.1.2015, 2018-24-HH.0 and 2025-10-HH.0 (PI M.G. Lattanzi), and grant 2025-10-HH.0 (PI M.G. Lattanzi to June 2026; PI R. Drimmel from June 2026 on) to INAF.
The {\it Gaia} mission website is \url{https://www.cosmos.esa.int/gaia}. The {\it Gaia} archive website is \url{https://archives.esac.esa.int/gaia}. The detailed list of acknowledgements for the {\it Gaia} mission and data processing can be found in \citet{DR4-DPACP-297} and at \url{https://gea.esac.esa.int/archive/documentation/GDR4/Miscellaneous/sec_acknowl}. Instructions for how to acknowledge the use of {\it Gaia} data are given at \url{https://www.cosmos.esa.int/web/gaia-users/credits}. This work acknowledges ISCRA for granting access to the LEONARDO supercomputer, owned by the EuroHPC Joint Undertaking and hosted by CINECA (Italy).
\end{acknowledgements}
% Please note that we have included the references below in
% order to compile the document, but we ask you to:
\bibliographystyle{bibtex/aa}
\bibliography{bib}

% %%%%%%%%%%%%%%%%%%%%%%%%%%%%%%%%%%%%%%%%%%%%%%%%%%%%%%%%%%%%%%
% Example below of non-structurated natbib references  
% To use the v8.3 macros with this form of composition of bibliography,
% the option "bibyear" should be added to the command line
% "\documentclass[bibyear]{aa}".
% %%%%%%%%%%%%%%%%%%%%%%%%%%%%%%%%%%%%%%%%%%%%%%%%%%%%%%%%%%%%%%

% \begin{thebibliography}{}

%   \bibitem[1966]{baker} Baker, N. 1966,
%       in Stellar Evolution,
%       ed.\ R. F. Stein,\& A. G. W. Cameron
%       (Plenum, New York) 333

%    \bibitem[1988]{balluch} Balluch, M. 1988,
%       A\&A, 200, 58

%    \bibitem[1980]{cox} Cox, J. P. 1980,
%       Theory of Stellar Pulsation
%       (Princeton University Press, Princeton) 165

%    \bibitem[1969]{cox69} Cox, A. N.,\& Stewart, J. N. 1969,
%       Academia Nauk, Scientific Information 15, 1

%    \bibitem[1980]{mizuno} Mizuno H. 1980,
%       Prog. Theor. Phys., 64, 544
   
%    \bibitem[1987]{tscharnuter} Tscharnuter W. M. 1987,
%       A\&A, 188, 55
  
%    \bibitem[1992]{terlevich} Terlevich, R. 1992, in ASP Conf. Ser. 31,
%       Relationships between Active Galactic Nuclei and Starburst Galaxies,
%       ed. A. V. Filippenko, 13

%    \bibitem[1980a]{yorke80a} Yorke, H. W. 1980a,
%       A\&A, 86, 286

%    \bibitem[1997]{zheng} Zheng, W., Davidsen, A. F., Tytler, D. \& Kriss, G. A.
%       1997, preprint
% \end{thebibliography}

%%%%%%%%%%%%%%%%%%%%%%%%%%%%%%%%%%%%%%%%%%%%%%%%%%%%%%%%%%%%%%%
% Appendices must be placed after   \end{thebibliography}
% They will be placed automatically on a new page.
%%%%%%%%%%%%%%%%%%%%%%%%%%%%%%%%%%%%%%%%%%%%%%%%%%%%%%%%%%%%%%%
\begin{appendix}
\section{Computational Deployment and Scalability}\label{sec:c_depl}

\subsection{Streaming Inference on HPC Clusters}
The full inference pipeline was deployed on the CINECA Leonardo supercomputer to process the complete {\it Gaia}~DR4 RR~Lyrae candidate sample produced by the SOS Cep\&RRL pipeline \citep{DR4-DPACP-274}, comprising 7\,258\,025 sources stored in a CSV file. Given the scale of the dataset, a streaming chunked-I/O strategy was adopted, combined with data-parallel multi-GPU execution via the SLURM workload manager.

\subsubsection*{Chunked Streaming I/O}
The input catalog is read lazily through \texttt{pandas} with a fixed chunk size of $600{\,}000$ rows, yielding 13 sequential chunks. Each chunk undergoes the full preprocessing sequence, blacklist filtering, NaN/Inf removal, and MinMax scaling, before being forwarded to the two-stage inference pipeline. A blacklist of 200,065 source IDs (188\,126 training sources and 11\,939 known contaminants) is pre-loaded into a hash set and applied per chunk in $O(n)$ time to prevent label leakage and avoid redundant computation on already-labeled objects. Sources with one or more missing or non-finite values in the required feature set are silently dropped prior to the Autoencoder, as they lie outside the support of the training distribution.

After each chunk is processed and its results appended to the per-worker output file, all intermediate NumPy arrays are explicitly deleted, and the garbage collector interface is called to prevent heap accumulation across the 13 successive chunks. Dynamic GPU memory growth is enforced via the environment variable, avoiding up-front reservation of the full device VRAM and allowing multiple workers to coexist on the same node.

\subsubsection*{Multi-GPU Data Parallelism}
The SLURM job is submitted allocating one independent Python process per GPU on a single node (32 CPU cores total, 123~GB RAM, 6-hour wall-time limit). Sharding is implemented at chunk granularity with no inter-process communication: worker $w \in \{0,1,2,3\}$ processes only those chunks with index $k$ satisfying $k \bmod 4 = w$, distributing 4~chunks to GPU~0 and 3~chunks each to GPUs~1--3. Each worker writes an independent output file; results from all shards are merged in a post-processing step.

The two stages of the pipeline exploit complementary parallelism backends:
  \begin{itemize}
    \item \textbf{Anomaly Filter (TensorFlow/Keras, GPU batch).}
    The Autoencoder (anomaly threshold at the 95th percentile of training reconstruction errors) is invoked, processing up to $\sim$600k feature vectors per chunk in $\sim$147 successive GPU microbatches. Sources whose reconstruction MSE exceeds the threshold are flagged as \textsc{Anomaly} and excluded from the Funnel.

    \item \textbf{Funnel Classifier (Joblib / TabPFN, CPU + GPU).} The three hierarchical classifiers are serialized with Joblib and loaded independently by each worker. The Gatekeeper (BalancedRandomForest) and Generalist (XGBoost) exploit all 8 per-worker CPU cores in parallel. The Specialist (TabPFN, using 32 estimators) executes its in-context Transformer inference on the assigned GPU. Sources routed to the Specialist with confidence below $\tau_{\mathrm{spec}} = 0.95$ are demoted and reclassified by the Generalist.
  \end{itemize}

  \subsection{Computational Cost}

\begin{figure*}[htbp]
    \centering
    \includegraphics[width=0.9\textwidth]{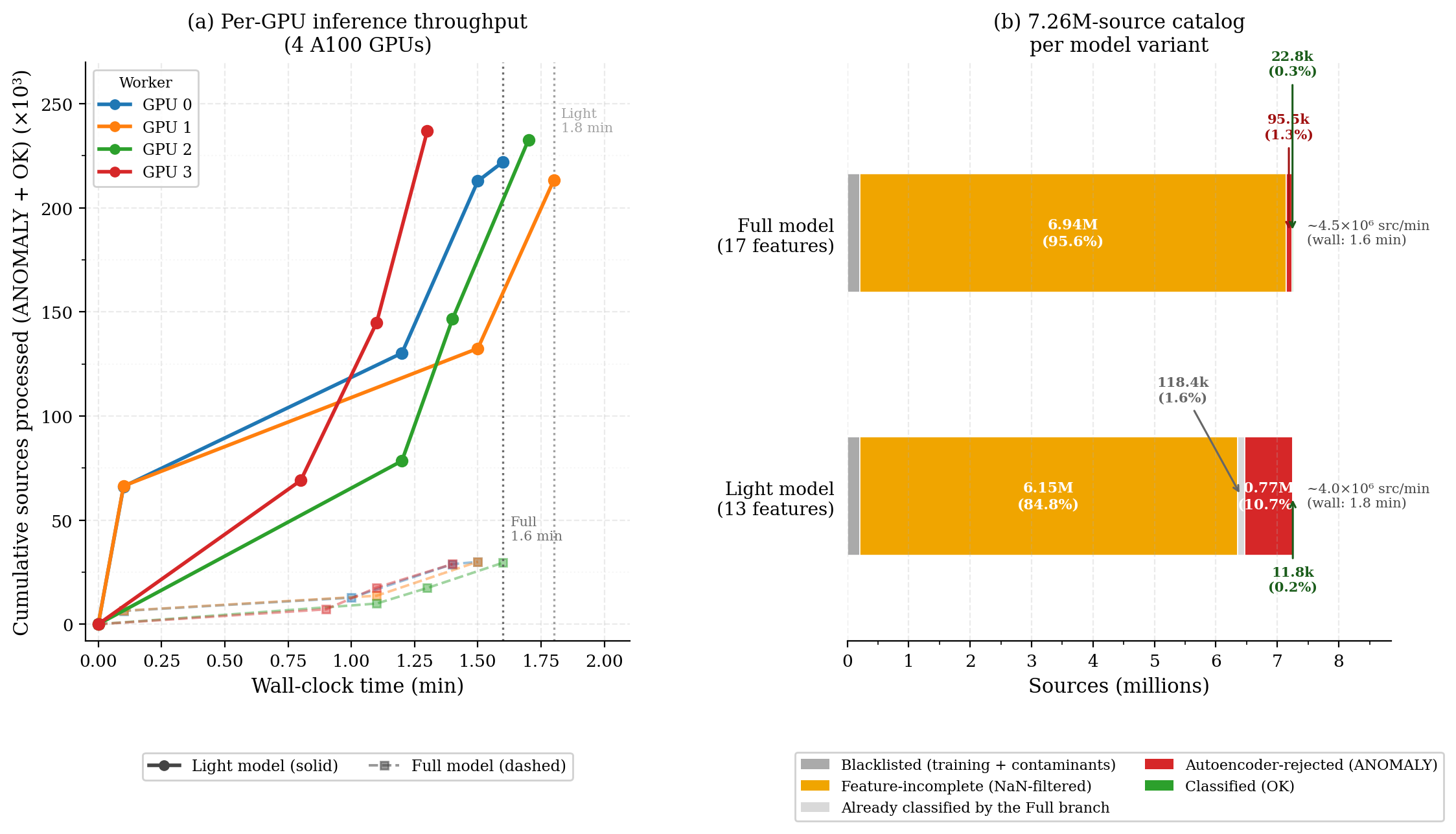}
    \caption{Computational performance of MACCHININOS on the CINECA Leonardo
    supercomputer (4 NVIDIA A100 GPUs, single node).
    \textbf{(a)} Cumulative number of sources processed (ANOMALY + OK) per GPU worker as a function of wall-clock time, for the Light model (solid lines) and Full model (dashed lines). Note that the vast majority of processed sources are Autoencoder-rejected anomalies; see panel~(b).
    Vertical dotted lines mark the total wall-clock completion time for each variant.
    \textbf{(b)} Fate of the 7.26M-source {\it Gaia}~DR4 candidate catalog for each model variant. Sources are partitioned into five categories: removed by the training/contaminant blacklist (gray); feature-incomplete and NaN-filtered before inference (orange); already classified by the Full branch and therefore skipped (light gray, Light model only); rejected by the Autoencoder anomaly filter (red); and successfully classified by the Funnel (green). Labeled slivers are annotated with arrows where the bar is too narrow to display inline.}
    \label{fig:computational_performance}
  \end{figure*}

  Figure~\ref{fig:computational_performance} and Table~\ref{tab:inference_time} summarize the inference performance measured directly from the SLURM execution for both model variants.

  \begin{table*}[!ht]
  \centering
  \caption{Inference statistics on the full {\it Gaia}~DR4 candidate catalog  (7\,258\,025 sources, CINECA Leonardo, 4 NVIDIA A100 GPUs). Wall-clock time is the elapsed time of the slowest worker across 13 chunks of 600\,000 rows. Throughput is total catalog size divided by wall-clock time. Source counts are derived from the output catalogs (\texttt{processed\_full\_catalog.csv}, \texttt{processed\_light\_catalog.csv}). For the Light model, a further 118\,373 sources with a complete 13-feature vector were skipped because already classified by the Full branch. Percentages are relative to the full catalogue; those in Table~\ref{tab:flow} are relative to the post-blacklist sample of 7\,057\,960 sources.}
  \label{tab:inference_time}
  \begin{tabular}{lcccccc}
  \hline
  \textbf{Model} & \textbf{Features} & \textbf{Wall-clock} &
  \textbf{Throughput} & \textbf{NaN-filtered} &
  \textbf{AE-rejected} & \textbf{Classified} \\
  \hline
  Full  & 17 & 1.6 min & $4.5{\times}10^6$ src min$^{-1}$ &
    6\,939\,587 (95.6\%) & 95\,529 (1.3\%) & 22\,844 (0.3\%) \\
  Light & 13 & 1.8 min & $4.0{\times}10^6$ src min$^{-1}$ &
    6\,153\,304 (84.8\%) & 774\,486 (10.7\%) & 11\,797 (0.2\%) \\
  \hline
  \end{tabular}
  \end{table*}

The entire 7.26M-source catalog is processed in under 2 minutes of wall-clock time in both configurations, with nearly identical completion times despite the Light model passing $\sim$6.6$\times$ more sources through the Autoencoder (786k vs.\ 118k). This is because the pipeline is I/O-bound: the dominant cost is reading, parsing, and NaN-filtering all 7.26M rows from disk on each worker (13 chunks of 600k rows each), regardless of how many sources ultimately reach the inference stages. The GPU Autoencoder absorbs the $6.6\times$ increase in inference volume with only a marginal time penalty ($+0.2$~min), as \texttt{batch\_size=4096} amortises the host-to-device transfer overhead across large contiguous batches. The large fraction of NaN-filtered sources (95.6\% for the Full model, 84.8\% for the Light model) reflects a structural property of the \textit{Gaia}~DR4 catalog: the Fourier-decomposition parameters ($\phi_{21}$, $\phi_{31}$, $R_{21}$, $R_{31}$) required by the Full model are published only where the SOS Fourier decomposition meets its significance criteria, which is not the case for the vast majority of the candidate catalog which is not the case for the vast majority of the candidate catalog.\footnote{Known RRLs are unaffected: they were cross-matched and validated independently through their \textit{Gaia} \texttt{source\_id} and coordinates \citep{DR4-DPACP-274}, so the requirement determines only the subset of sources to which the classifier is applied. For new candidates, demanding complete Fourier parameters is a deliberate choice, made to maximise purity.}. The 13-feature Light model imposes a less stringent completeness requirement: 12.5\% of the full catalogue pass the NaN filter, against 1.6\% for the Full model. Of these, the 1.6\% already covered by the Full branch are not reprocessed, leaving 10.8\% of the catalogue to the Light branch. Applied to the 188\,126 verified RRLs of the training sample, this requirement proves strongly sub-type dependent: a complete 17-feature vector is available for $93.6\%$ of the RRab and $58.3\%$ of the RRc, but for only $6.2\%$ of the RRd (the corresponding fractions for the 13-feature set are $99.5\%$, $83.2\%$ and $13.9\%$). This is what reduces the merged rare class to the few hundred training examples quoted in Sect.~\ref{subsec:cascade}. The effect is not driven by sampling alone: the RRd have the highest median number of clean $G$-band epochs of any sub-type (77, against 73 for the RRab), yet by far the lowest completeness. A detailed discussion is deferred to \citet{DR4-DPACP-274}. Of the sources that do reach the Autoencoder, rejection rates are 80.7\% for the Full model (95\,529 out of 118\,373) and 98.5\% for the Light model (774\,486 out of 786\,283), confirming that the anomaly filter acts as an effective first-pass discriminator against non-RR~Lyrae contaminants in both configurations. The final classified catalogs contain 22\,844 sources (Full model) and 11\,797 sources (Light model), representing the pipeline's high-confidence RR~Lyrae candidates across the two feature regimes.

% ------------------------------------------------------------
\section{Autoencoder Filter Efficacy}
\label{sec:ae}
\begin{figure*}[htbp]
    \centering
    \includegraphics[width=\linewidth]{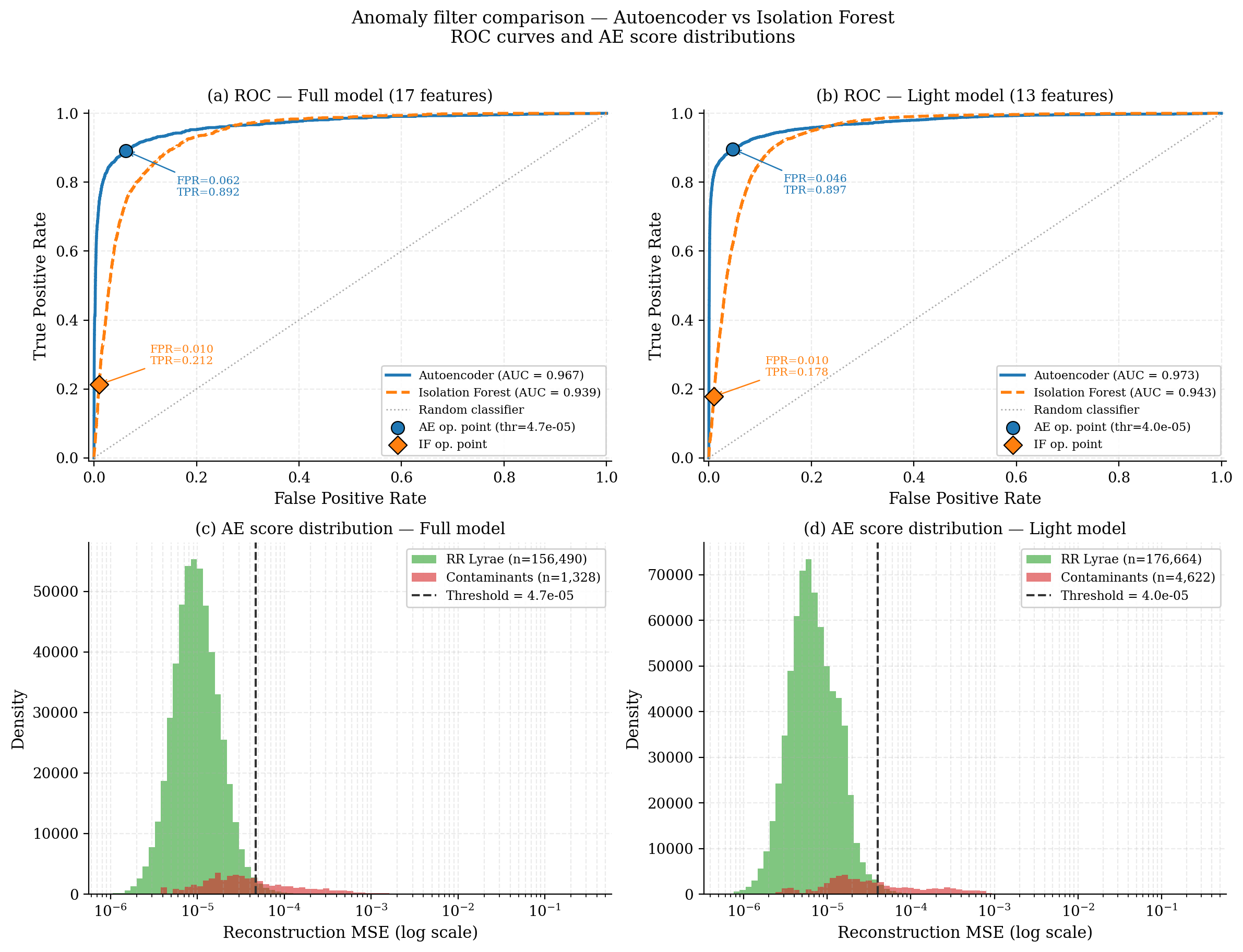}
    \caption{Anomaly filter comparison for the Full (left) and Light (right) model variants.  Top: ROC curves for the Autoencoder (solid blue) and Isolation Forest (dashed orange); red dot marks the AE operating threshold. Bottom: AE reconstruction MSE distributions for RR~Lyrae inliers (green) and contaminants (red); dashed line marks~$\tau$.}
    \label{fig:ae_roc}
\end{figure*}

% ------------------------------------------------------------
The Autoencoder (AE) is the pipeline's first gate: sources whose reconstruction MSE exceeds a threshold~$\tau$ are flagged as \textsc{anomaly} and excluded from downstream classification.  We compare the AE against an Isolation Forest (IF,~$n_{\text{trees}}=500$, \texttt{contamination}~$= 0.01$) trained on the same inliers, using the same function deployed in the production pipeline on CINECA Leonardo. Both models are evaluated on catalogued contaminants as positives and RR~Lyrae training examples as negatives, so that the true-positive rate measures the fraction of contaminants correctly flagged and the false-positive rate the fraction of genuine RR~Lyrae wrongly rejected. Figure~\ref{fig:ae_roc} shows ROC curves (top) and AE score distributions (bottom).  The operating thresholds, set at the 95th percentile of the training reconstruction error and stored in each model's \texttt{metadata.json}, are $\tau_{\text{full}} = 3.46\times 10^{-5}$ and $\tau_{\text{light}} = 3.04\times 10^{-5}$.

\begin{itemize}
    \item \textbf{Full model.}  The AE reaches AUC~$= 0.977$, operating at FPR~$= 0.051$, TPR~$= 0.915$; the IF attains AUC~$= 0.939$, with an operating point of FPR~$= 0.010$, TPR~$= 0.212$.
    \item \textbf{Light model.}  The AE reaches AUC~$= 0.974$ (FPR~$= 0.051$, TPR~$= 0.907$); the IF attains AUC~$= 0.943$, with an operating point of FPR~$= 0.010$, TPR~$= 0.178$.
\end{itemize}

The AE outperforms the IF by $\sim\!3$--$4$ AUC points on both variants. The gap at the operating point is far more striking: at equal or lower false-positive rate on inliers (FPR~$\sim 0.01$), the IF flags only $21\%$ (Full) and $18\%$ (Light) of known contaminants, compared to $\sim 91\%$ for the AE. This is a direct consequence of the IF threshold calibration: with \texttt{contamination}~$= 0.01$, the decision boundary is set conservatively to flag only the $1\%$ most anomalous inliers, which leaves most contaminants, which share similar Fourier features with genuine RR~Lyrae, inside the inlier manifold. This confirms that the Fourier feature space does not isolate contaminants well by path-length anomaly, but the AE's reconstruction-error signal is a far more discriminative separating criterion. The gap is also larger on Average Precision (AE: $0.695$/$0.769$ vs IF: $0.116$/$0.266$), reflecting the IF's difficulty in separating inliers from contaminants in the high-dimensional Fourier feature space. The two variants achieve comparable AUC ($0.977$ vs $0.974$), but the Light model shows higher AP ($0.769$ vs $0.695$): the contaminants available for the Full model are pre-selected for photometric quality, making them harder to distinguish from genuine RR~Lyrae, whereas the broader Light contaminant pool includes more photometrically diverse objects that the AE identifies more easily. Both AE variants flag $\sim 91\%$ of known contaminants at the operating threshold while retaining $\sim 95\%$ of the genuine RR~Lyrae (FPR~$= 0.051$). The $\sim\!5\%$ that are excluded have atypical light curves; they are conservatively rejected rather than risk misclassification in later stages.

\end{appendix}
\end{document}